\documentclass[aps,physrev,reprint,superscriptaddress,floatfix]{revtex4-2}

\usepackage{microtype}
\usepackage{chemformula} 
\usepackage[T1]{fontenc} 
\usepackage{physics}
\usepackage{graphicx}
\usepackage{booktabs}
\usepackage{multirow}
\usepackage{makecell}
\usepackage[colorlinks=true,linkcolor=blue,anchorcolor=blue,citecolor=blue,urlcolor=blue,bookmarks=true]{hyperref}
\usepackage[capitalise]{cleveref}
\crefname{subsection}{Sec.}{Secs.}
\Crefname{subsection}{Sec.}{Secs.}
\newcommand{\ms}{\mathbf{S}}

\begin{document}

\title{Spin-helix geometry governs the Edelstein effect in $p$-wave magnets}

\author{Haozhou Cai}
\affiliation{State Key Laboratory of Low Dimensional Quantum Physics and Department of Physics, Tsinghua University, Beijing 100084, China}

\author{Jian Wu}
\affiliation{State Key Laboratory of Low Dimensional Quantum Physics and Department of Physics, Tsinghua University, Beijing 100084, China}
\affiliation{Frontier Science Center for Quantum Information, Beijing, China}

\author{Weiyi Pan}
\email{Weiyi.Pan@physik.uni-regensburg.de}
\affiliation{Institute for Theoretical Physics, University of Regensburg, 93040 Regensburg, Germany}

\date{\today}

\begin{abstract}
Coplanar spin helices can host odd-parity $p$-wave magnetism, whose momentum-antisymmetric spin splitting enables a nonrelativistic Edelstein effect. How helix geometry controls the Edelstein tensor $\chi$, however, remains unclear. Here, using symmetry analysis, tight-binding modeling, and first-principles calculations, we establish how the propagation vector, spin-plane orientation, and chirality govern $\chi$. Without spin-orbit coupling (SOC), coplanar helices yield a purely time-reversal-even ($\mathcal{T}$-even) response: the propagation vector and compatible crystal symmetries select the active electric-field components, the spin-plane normal $\hat{\mathbf n}$ fixes the induced-spin axis, and chirality reversal flips the sign. SOC allows additional tensor components, yet in centrosymmetric parent crystals inversion-related helices still exhibit simultaneously reversed $\chi$ and ferroelectric polarization. Three competing helices in hole-doped monolayer \ch{NiI2} exhibit distinct tensor forms, maximum $|\chi_{ij}|$ values of $0.22$--$0.32\,\hbar/(\mathrm{V\cdot\text{\AA}})$ with SOC, and canting-induced out-of-plane spin accumulation. These findings offer routes to electrically controlling spin accumulation and probing magnetic order in spiral multiferroics. 
\end{abstract}

\maketitle

\section{Introduction}

Beyond conventional ferromagnets and spin-degenerate antiferromagnets, compensated magnets can host momentum-dependent spin splitting even without relativistic spin-orbit coupling (SOC) \cite{hayamiSpontaneousAntisymmetricSpin2020,smejkalConventionalFerromagnetismAntiferromagnetism2022,smejkalEmergingResearchLandscape2022,caiReversibleNonrelativisticMagnon2026b,liuSpinGroupSymmetryMagnetic2022,xiaoSpinSpaceGroups2024,chenEnumerationRepresentationTheory2024,jiangEnumerationSpinSpaceGroups2024}. Whereas collinear altermagnets exhibit even-parity ($d$-, $g$-, or $i$-wave) spin splitting in momentum space, noncollinear compensated magnets can host odd-parity ($p$-, $f$-, or $h$-wave) spin splitting even in the absence of SOC \cite{yuOddParityMagnetismDriven2025}. As the lowest-order odd-parity phase, $p$-wave magnetism features momentum-antisymmetric spin splitting polarized along a single spin axis \cite{hellenesPwaveMagnets2024,brekkeMinimalModelsTransport2024,mitscherlingMicroscopicOriginpwave2026}. In spintronics, odd-parity spin textures enable charge-to-spin conversion via the Edelstein effect (EE) \cite{edelsteinSpinPolarizationConduction1990,johanssonTheoreticalAspectsEdelstein2016}, described linearly by $\delta S_i = \chi_{ij}E_j$, where an applied electric field $E_j$ induces a nonequilibrium spin accumulation $\delta S_i$. Unlike conventional realizations relying on heavy-element SOC \cite{yangMomentumSpaceSpinAntivortex2022,panMultistateManipulationChargespin2026}, inversion-breaking noncollinear magnets can generate a nonrelativistic EE directly through magnetic exchange \cite{gonzalez-hernandezNonrelativisticTorqueEdelstein2024a,chakrabortyHighlyEfficientNonrelativistic2025,pariNonrelativisticLinearEdelstein2025,huSpinHallEdelstein2025}.

Helimagnets provide a natural platform for both $p$-wave order and the resulting EE: $p$-wave magnetism has recently been reported in insulating \ch{NiI2} \cite{songElectricalSwitchingPwave2025} as well as metallic \ch{Gd3Ru4Al12} \cite{yamadaMetallicPwaveMagnet2025} and \ch{EuSi} \cite{chengEvidencePwaveMagnetism2026}, while a sizable nonrelativistic EE has been predicted in helical \ch{EuIn2As2} \cite{pariNonrelativisticLinearEdelstein2025}. A recent analytical study has also demonstrated how a chirality-dependent EE arises from spin spirals in the nonrelativistic limit \cite{gobelExactTheoryChiralitydependent2026}.
Beyond the existence of this response, spin helices possess distinctive geometric degrees of freedom, including the propagation vector $\mathbf{q}$, the spin-plane orientation, and the sense
of spin rotation. For a fixed sign convention of $\mathbf{q}$, the latter two can be jointly characterized by the oriented spin-plane normal $\hat{\mathbf n}$. The geometric versatility of spin helices raises a fundamental question: can the active electric-field components, the induced-spin direction, and the sign of the Edelstein response be independently controlled through the geometry of the magnetic order? Moreover, how are these geometric relations modified when SOC couples the spin and real-space degrees of freedom? Establishing such relations is essential for understanding and designing charge-to-spin conversion in helical magnets.

The van der Waals multiferroic \ch{NiI2} provides a versatile material platform for addressing these questions. Competing magnetic interactions lead to a pronounced thickness dependence of its spin-helix geometry \cite{liRealisticSpinModel2023,liuCompetingMultiferroicPhases2024,panLongrangeMagnetoelectricityTypeII2026}. In the monolayer limit, the nature of the spin helix remains debated, with both proper-screw and canted-cycloidal configurations proposed \cite{songEvidenceSinglelayerVan2022,aminiAtomicScaleVisualizationMultiferroicity2024,miaoSpinresolvedImagingAtomicscale2025}. This raises the possibility of using the EE not only as a functional response but also as an electrical probe of the underlying magnetic geometry upon carrier doping \cite{lebedevElectricalInterrogationThicknessDependent2023,liuDensityFunctionalTheory2023}.
Beyond the nonrelativistic regime, SOC plays a twofold role in \ch{NiI2}. First, SOC couples spin and lattice degrees of freedom \cite{zhangBulkPhotovoltaicEffects2024,hodtFateWaveSpin2025,etxebarriaCrystalTensorProperties2025}, breaking the independent spin-rotation symmetry and modifying the symmetry constraints on the Edelstein tensor. Second, SOC mediates the coupling between spin chirality and ferroelectric polarization \cite{katsuraSpinCurrentMagnetoelectric2005,xiangGeneralTheoryFerroelectric2011,wangMicroscopicEvidenceSpinDriven2026,priessnitzFerroelectricpwaveMagnets2026}, giving rise to type-II multiferroicity in \ch{NiI2} from the bulk \cite{kuindersmaMagneticStructuralInvestigations1981,kurumajiMagnetoelectricResponsesInduced2013} down to the monolayer limit \cite{juPossiblePersistenceMultiferroic2021,songEvidenceSinglelayerVan2022,aminiAtomicScaleVisualizationMultiferroicity2024,wangMicroscopicEvidenceSpinDriven2026}. These developments motivate exploring whether electrically addressable spin chirality can be exploited to control charge-to-spin conversion in helical multiferroics.

Here, combining symmetry analysis, tight-binding modeling, and first-principles calculations, we establish geometric relations governing the EE in uniform coplanar spin helices. Without SOC, the Edelstein tensor factorizes into a form of at most rank one: the propagation vector and compatible crystal symmetries select the active electric-field components, while the spin-plane normal determines the induced-spin direction. Rotating the spin plane steers the induced spin, whereas chirality reversal flips its sign. SOC generally breaks this factorization, but in centrosymmetric parent crystals the sign reversal between inversion-related helical states remains exact. First-principles calculations for competing helices in monolayer \ch{NiI2} reveal distinct symmetry-governed responses, while calculations for \ch{NiCl2} illustrate the approximate validity of the nonrelativistic relations in the weak-SOC regime. These findings establish a geometric framework for controlling charge-to-spin conversion and identifying magnetic orders in helical multiferroics.

\section{Results}

\subsection{Geometric principles of the nonrelativistic Edelstein effect}\label{subsec:minimal_model}

\begin{figure*}[htb]
    \centering
    \includegraphics[width=0.98\textwidth]{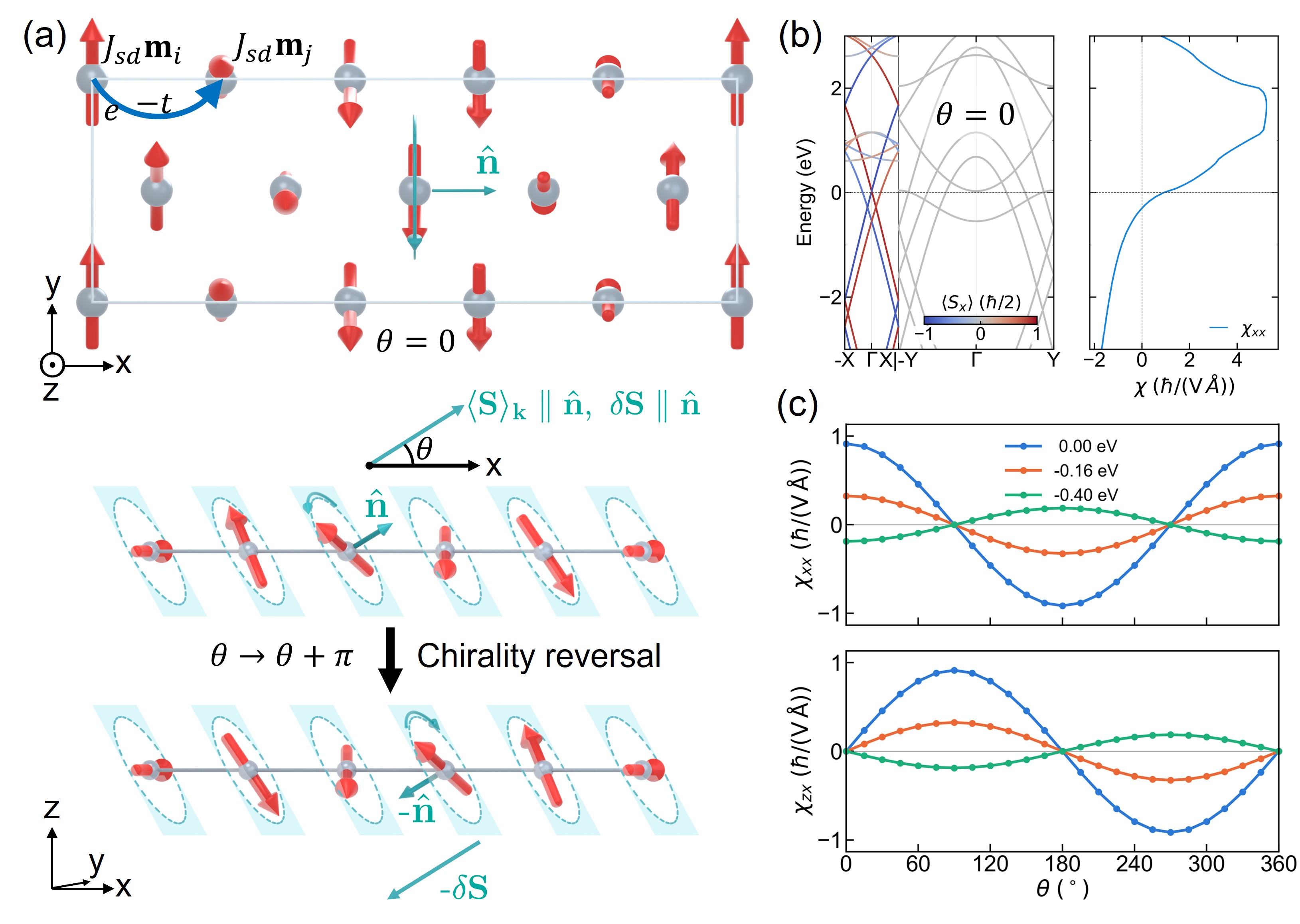}
    \caption{\textbf{Minimal tight-binding model of the nonrelativistic Edelstein effect in helical $p$-wave magnets.} (a) Top ($x$--$y$) view of a commensurate $x$-propagating proper-screw helix ($\theta = 0$, spins in the $y$--$z$ plane) on a 2D triangular lattice ($t = J_{sd} = 1$~eV), and side ($x$--$z$) views illustrating a finite tilt $\theta$ of the spin-plane normal $\hat{\mathbf{n}} = (\cos\theta, 0, \sin\theta)$ from $+x$ in the $x$--$z$ plane and chirality reversal ($\theta \to \theta + \pi$), which inverts $\hat{\mathbf{n}}$, $\langle\ms\rangle_{\mathbf{k}}$, and $\delta\ms$. (b) Electronic band structure projected onto $\langle S_x\rangle$ (left) and nonrelativistic Edelstein response $\chi_{xx}$ (right) for $\theta=0$ without SOC. The energy axis is referenced to the half-filling level ($0$~eV), showing band energy on the left and the Fermi level $E_F$ on the right. (c) Dependence of $\chi_{xx}$ (top) and $\chi_{zx}$ (bottom) on $\theta \in [0^\circ, 360^\circ]$ at $E_F = 0$, $-0.16$, and $-0.40$~eV.}
    \label{fig:model}
\end{figure*}

To elucidate the fundamental connection between spin-helix geometry and the EE, we first examine the symmetry constraints in the nonrelativistic regime using a minimal tight-binding model \cite{hellenesPwaveMagnets2024,brekkeMinimalModelsTransport2024} on a triangular lattice with primitive vectors $\mathbf{a}_1 = (a,0)$ and $\mathbf{a}_2 = (-a/2, \sqrt{3}a/2)$ (\cref{fig:model}). Each lattice site $\mathbf{r}_i$ hosts a localized unit magnetic moment forming a uniform single-$\mathbf{q}$ coplanar helix,
\begin{equation*}
    \begin{aligned}
        \mathbf{m}_i &= \mathbf{e}_a\cos\varphi_i + \mathbf{e}_b\sin\varphi_i, \\
        \varphi_i &= \mathbf{q}\cdot\mathbf{r}_i + \varphi_0, \qquad \mathbf{e}_b = \hat{\mathbf{n}} \times \mathbf{e}_a,
    \end{aligned}
\end{equation*}
where $\mathbf{q}$ is the propagation wave vector, $\varphi_0$ specifies the initial phase, and the orthonormal vectors $(\mathbf{e}_a, \mathbf{e}_b)$ span the spin rotation plane with oriented unit normal $\hat{\mathbf{n}}$. For a fixed sign convention of $\mathbf q$, reversing $\hat{\mathbf n}$ reverses the sense of spin rotation. Itinerant $s$-like electrons hop between nearest-neighbor sites and couple to $\{\mathbf{m}_i\}$ through on-site $s$--$d$ exchange:
\begin{equation}\label{eq:tb_model}
    H = -t \sum_{\langle i,j \rangle, \alpha} (c_{i\alpha}^\dagger c_{j\alpha}+\mathrm{h.c.}) + J_{sd} \sum_{i,\alpha,\beta} c_{i\alpha}^\dagger \left(\boldsymbol{\sigma} \cdot \mathbf{m}_i\right)_{\alpha\beta} c_{i\beta},
\end{equation}
where $c_{i\alpha}^\dagger$ ($c_{i\alpha}$) creates (annihilates) an electron with spin $\alpha$ at site $\mathbf{r}_i$, $t$ is the nearest-neighbor hopping integral, $J_{sd}$ is the exchange coupling, and $\boldsymbol{\sigma} = (\sigma_x, \sigma_y, \sigma_z)$ is the vector of Pauli matrices.

Without SOC, two spin symmetries \cite{liuSpinGroupSymmetryMagnetic2022} govern the electronic structure and the EE tensor $\chi = \chi^{\mathrm{even}} + \chi^{\mathrm{odd}}$ [$\mathcal{T}$-even and $\mathcal{T}$-odd parts, where $\mathcal{T}$ denotes antiunitary time reversal; Methods and Supplemental Material (SM)~\cite{supp} Sec.~S1]:
\begin{enumerate}
    \item \textit{Spin-translation symmetry} $g_\varphi = [C_{\hat{\mathbf{n}}}(\varphi)\|\boldsymbol{\tau}]$: For a uniform single-$\mathbf{q}$ helix, translating the magnetic texture by a lattice vector $\boldsymbol{\tau}$ shifts the spiral phase at each site by $-\varphi$ [$\varphi = \mathbf{q}\cdot\boldsymbol{\tau} \pmod{2\pi}$], compensated by a spin rotation $C_{\hat{\mathbf{n}}}(\varphi)$ about $\hat{\mathbf{n}}$. Because $g_\varphi$ commutes with $H$ and preserves $\mathbf{k}$, the spin expectation value $\langle\ms\rangle_{n\mathbf{k}} \equiv \mel{n\mathbf{k}}{\hat{\ms}}{n\mathbf{k}}$ ($\hat{\ms} = \frac{\hbar}{2}\boldsymbol{\sigma}$) of any nondegenerate Bloch state (or degenerate-subspace average) satisfies $\langle\ms\rangle_{n\mathbf{k}} = C_{\hat{\mathbf{n}}}(\varphi)\langle\ms\rangle_{n\mathbf{k}}$, locking $\langle\ms\rangle_{n\mathbf{k}} \parallel \hat{\mathbf{n}}$ whenever $\varphi \not\equiv 0 \pmod{2\pi}$.
    \item \textit{Coplanar spin-only symmetry} $[C_{2\perp}\mathcal{T}\|E]$ ($C_{2\perp} \equiv C_{\hat{\mathbf{n}}}(\pi)$, with identity $E$): Present in any coplanar magnetic order without SOC, this antiunitary operation maps $\mathbf{k} \to -\mathbf{k}$ and $(\ms_\parallel, S_\perp) \to (\ms_\parallel, -S_\perp)$ for the in-plane $\ms_\parallel$ and normal $S_\perp$ spin components, taking each Bloch state $\ket{n\mathbf{k}}$ to a partner $\ket{\bar{n},-\mathbf{k}}$ with the same energy and reversed $\langle S_\perp\rangle$. Alone, it imposes $\chi^{\mathrm{even}} = C_{2\perp}\chi^{\mathrm{even}}$ ($\delta\ms^{\mathrm{even}} \parallel \hat{\mathbf{n}}$) and $\chi^{\mathrm{odd}} = -C_{2\perp}\chi^{\mathrm{odd}}$ ($\delta\ms^{\mathrm{odd}} \perp \hat{\mathbf{n}}$). In a helix, combining it with $g_\varphi$ ($\langle\ms\rangle_{n\mathbf{k}} \parallel \hat{\mathbf{n}}$) enforces
    \begin{equation*}
        \epsilon_{\bar{n},-\mathbf{k}}=\epsilon_{n\mathbf{k}},\qquad
        \langle\ms\rangle_{\bar{n},-\mathbf{k}}=-\langle\ms\rangle_{n\mathbf{k}},
    \end{equation*}
    for nondegenerate bands ($\bar{n}=n$ in energy ordering) and degenerate-subspace averages, yielding odd-parity spin splitting wherever $\langle\ms\rangle_{n\mathbf{k}} \neq \mathbf{0}$. Meanwhile, for $\varphi \not\equiv 0 \pmod{2\pi}$, $g_\varphi$ also requires $\chi^{\mathrm{odd}} = C_{\hat{\mathbf{n}}}(\varphi)\chi^{\mathrm{odd}}$ ($\delta\ms^{\mathrm{odd}} \parallel \hat{\mathbf{n}}$), forcing $\chi^{\mathrm{odd}} = 0$.
\end{enumerate}

The above symmetry constraints imply that the nonrelativistic Edelstein tensor of a uniform noncollinear coplanar spin helix factorizes into a form of at most rank one,
\begin{equation}\label{eq:rank_one}
    \chi^{\mathrm{even}} = \hat{\mathbf{n}}\otimes\boldsymbol{\eta}, \qquad \chi^{\mathrm{odd}} = 0,
\end{equation}
so that $\delta\ms = \hat{\mathbf{n}}(\boldsymbol{\eta}\cdot\mathbf{E})$. Moreover, because a global spin rotation $R \in \mathrm{SO}(3)$ of $\{\mathbf{m}_i\}$ leaves the nonrelativistic energy spectrum and velocity matrix elements invariant while rotating the spin matrix elements by $R$, the Edelstein tensor transforms as
\begin{equation}\label{eq:spin_rot}
    \chi[\{R\mathbf{m}_i\}] = R\chi[\{\mathbf{m}_i\}].
\end{equation}
Combined with Eq.~\eqref{eq:rank_one}, Eq.~\eqref{eq:spin_rot} implies that the real-space vector $\boldsymbol{\eta}$ is independent of both the spin-plane normal $\hat{\mathbf{n}}$ and the initial phase $\varphi_0$ (which corresponds to a spin rotation about $\hat{\mathbf{n}}$), and is constrained solely by the crystal symmetries compatible with $\mathbf{q}$. Thus $\boldsymbol{\eta}$ selects the active electric-field components, whereas $\hat{\mathbf{n}}$ fixes the induced-spin axis and chirality reversal ($\hat{\mathbf{n}}\to -\hat{\mathbf{n}}$ at fixed $\mathbf{q}$) reverses the sign of $\chi$. In general, $\boldsymbol{\eta}$ need not be parallel to $\mathbf{q}$, and its magnitude and sign depend on the electronic structure, carrier filling, and scattering conditions.

If the helix admits a half-period lattice translation $\boldsymbol{\tau}_{1/2}$ satisfying $\mathbf{q}\cdot\boldsymbol{\tau}_{1/2} \equiv \pi \pmod{2\pi}$, this translation reverses every local moment, giving $g_\pi = [C_{2\perp}\|\boldsymbol{\tau}_{1/2}]$. Combining $g_\pi$ with $[C_{2\perp}\mathcal{T}\|E]$ yields the time-reversed half-period translation $\mathcal{T}\boldsymbol{\tau}_{1/2}$. Crucially, unlike $g_\varphi$ and $[C_{2\perp}\mathcal{T}\|E]$, $\mathcal{T}\boldsymbol{\tau}_{1/2}$ survives SOC and acts as effective time reversal $1'$ in the magnetic point group, continuing to forbid the $\mathcal{T}$-odd response ($\chi^{\mathrm{odd}} = 0$).

To illustrate these symmetry rules numerically, we set $t = J_{sd} = 1$~eV and $a = 1$~\AA, referencing energies to the half-filling level. We consider the commensurate $x$-propagating helix in \cref{fig:model}(a) with wave vector $\mathbf{q} = \tfrac{2\pi}{5a}\hat{\mathbf{x}}$ (period $5a$) and a ten-site rectangular supercell spanned by $\mathbf{A} = 5\mathbf{a}_1$ and $\mathbf{B} = \mathbf{a}_1 + 2\mathbf{a}_2$. Here the lattice translation $\boldsymbol{\tau}_{1/2} = \tfrac{1}{2}(\mathbf{A}+\mathbf{B}) = (5a/2, \sqrt{3}a/2)$ satisfies $\mathbf{q}\cdot\boldsymbol{\tau}_{1/2} = \pi$ and reverses every local moment. With $\mathbf{e}_a = \hat{\mathbf{y}}$, $\varphi_0 = 0$, and a spin-plane normal $\hat{\mathbf{n}} = (\cos\theta, 0, \sin\theta)$ tilted by $\theta$ in the $x$--$z$ plane, $\theta = 0$ realizes the proper-screw configuration with spins rotating in the $y$--$z$ plane.

\Cref{fig:model}(b) displays the resulting electronic band structure and nonrelativistic Edelstein response at $\theta = 0$, evaluated from the Kubo formula [Eq.~\eqref{eq:kubo_even} in Methods] with a disorder broadening $\Gamma = 0.01$~eV. Along the propagation path $-\mathrm{X}\text{--}\Gamma\text{--}\mathrm{X}$ ($k_y = 0$), the bands exhibit pronounced momentum-antisymmetric spin splitting, while the transverse projections vanish throughout the Brillouin zone, $\langle S_y\rangle_{n\mathbf{k}} = \langle S_z\rangle_{n\mathbf{k}} = 0$ (SM~\cite{supp} Fig.~S1). Along the perpendicular path $-\mathrm{Y}\text{--}\Gamma\text{--}\mathrm{Y}$ ($k_x = 0$), $M_x$ reflects $x \to -x$ and reverses the spin chirality, while a $180^\circ$ spin rotation $C_{2y}$ restores it; the combined operation $[C_{2y}\|M_x]$ leaves the $k_x = 0$ line invariant while flipping $S_x \to -S_x$, which together with $g_\pi$ protects a spin-degenerate nodal line (SM~\cite{supp} Sec.~S2, Fig.~S1). Meanwhile, the pure lattice twofold rotation $[E\|C_{2x}]$ maps $(k_x,k_y)\to(k_x,-k_y)$ without rotating the spin, making the normal spin polarization even in $k_y$ ($p_x$-wave texture). Under this same operation, $(E_x, E_y) \to (E_x, -E_y)$ while $\delta\ms \to \delta\ms$, enforcing $\chi_{iy} = 0$ in $\delta\ms = \chi\mathbf{E}$. Consequently, only the electric-field component along the propagation axis ($E_x$) induces a net spin accumulation: it displaces the Fermi sea along $k_x$ where the spin polarization is odd, producing $\delta S_x$ with $\chi_{xx} \sim 1\,\hbar/(\mathrm{V\cdot\text{\AA}})$ at $E_F=0$ [\cref{fig:model}(b)].

\begin{table*}[htb]
    \centering
    \caption{\textbf{Symmetry analysis and $\mathcal{T}$-even Edelstein tensors of three commensurate helices in monolayer \ch{NiI2} without and with SOC.} Labels encode the propagation axis ($x,y$), spiral type (proper screw PS, canted cycloid CC, canted screw CS), and \ch{Ni} sites per magnetic supercell ($10,10,6$); $\mathbf{q}$, $\hat{\mathbf{n}}$, and $\mathbf{m}_1$ ($\varphi_0=0$) are the propagation vector, oriented spin-plane normal, and reference \ch{Ni} moment direction. In $\delta\ms=\chi\mathbf{E}$, only the first two columns $(\chi_{ix},\chi_{iy})$ for an in-plane electric field are shown. Without SOC, the spin point group (SPG) is $r_s\times\mathcal{R}_s$, with coplanar spin-only group $r_s=\{[E\|E],[C_{2\perp}\mathcal{T}\|E]\}$ [$C_{2\perp}\equiv C_{\hat{\mathbf{n}}}(\pi)$] and nontrivial part $\mathcal{R}_s$ given by its extended symbol \cite{pariNonrelativisticLinearEdelstein2025} and unitary generators: presuperscripts denote spin operations, $2$ and $m$ denote $C_{2x}$ and $M_x$, and ${}^{N_n}1$ denotes $[C_{Nn}\|E]$ ($N=10,10,6$; $n\equiv\hat{\mathbf{n}}$, with $n=x$ for x-PS-10). With SOC, magnetic point groups (MPG) use UNI symbols \cite{campbellIntroducingUnifiedMagnetic2022}. Fractional translations are suppressed in all point-group generators.}
    \label{tab:symmetry}
    \setlength{\tabcolsep}{4.5pt}
    \renewcommand{\arraystretch}{1.4}
    \begin{tabular}{cccccccc}
        \toprule
        \multirow{2}{*}{Structure} & \multirow{2}{*}{$\mathbf{q}$} & \multirow{2}{*}{$\hat{\mathbf{n}}$} & \multirow{2}{*}{$\mathbf{m}_1$} & \multicolumn{2}{c}{\textbf{Without SOC}} & \multicolumn{2}{c}{\textbf{With SOC}} \\
        \cmidrule(lr){5-6} \cmidrule(lr){7-8}
        & & & & \makecell{Nontrivial SPG $\mathcal R_s$\\(Generators)} & $\chi$ ($\mathcal{T}$-even) & \makecell{MPG\\(Generators)} & $\chi$ ($\mathcal{T}$-even) \\
        \midrule
        x-PS-10 & $\tfrac{2\pi}{5a}\hat{\mathbf{x}}$ & $(1,0,0)$ & $(0,1,0)$ & \makecell{${}^{10_x}1\,{}^{1}2/{}^{2_y}m$\\$[E\|C_{2x}],[C_{2y}\|M_x],$\\$[C_{10x}\|E]$} & $\begin{pmatrix} \chi_{xx} & 0 \\ 0 & 0 \\ 0 & 0 \end{pmatrix}$ & \makecell{$2.1'$\\$C_{2x},\;\mathcal{T}$} & $\begin{pmatrix} \chi_{xx} & 0 \\ 0 & \chi_{yy} \\ 0 & \chi_{zy} \end{pmatrix}$ \\
        x-CC-10 & $\tfrac{2\pi}{5a}\hat{\mathbf{x}}$ & $(0,\tfrac{1}{\sqrt{3}},\sqrt{\tfrac{2}{3}})$ & $(1,0,0)$ & \makecell{${}^{10_n}1\,{}^{1}2/{}^{2_x}m$\\$[E\|C_{2x}],[C_{2x}\|M_x],$\\$[C_{10n}\|E]$} & $\begin{pmatrix} 0 & 0 \\ \chi_{yx} & 0 \\ \sqrt{2}\chi_{yx} & 0 \end{pmatrix}$ & \makecell{$m.1'$\\$M_x,\;\mathcal{T}$} & $\begin{pmatrix} 0 & \chi_{xy} \\ \chi_{yx} & 0 \\ \chi_{zx} & 0 \end{pmatrix}$ \\
        y-CS-6 & $\tfrac{2\pi}{3\sqrt{3}a}\hat{\mathbf{y}}$ & $(0,-\sqrt{\tfrac{2}{3}},\tfrac{1}{\sqrt{3}})$ & $(1,0,0)$ & \makecell{${}^{6_n}1\,{}^{2_x}2/{}^{1}m$\\$[C_{2x}\|C_{2x}],[E\|M_x],$\\$[C_{6n}\|E]$} & $\begin{pmatrix} 0 & 0 \\ 0 & \chi_{yy} \\ 0 & -\chi_{yy}/\sqrt{2} \end{pmatrix}$ & \makecell{$2.1'$\\$C_{2x},\;\mathcal{T}$} & $\begin{pmatrix} \chi_{xx} & 0 \\ 0 & \chi_{yy} \\ 0 & \chi_{zy} \end{pmatrix}$ \\
        \bottomrule
    \end{tabular}
\end{table*}

Tilting $\hat{\mathbf{n}}(\theta)=(\cos\theta,0,\sin\theta)$ [\cref{fig:model}(a)] corresponds to a global spin rotation $R_y(-\theta)$ of $\{\mathbf{m}_i\}$ about the $y$ axis, giving $\chi(\theta)=R_y(-\theta)\chi(0)$ without SOC [Eq.~\eqref{eq:spin_rot}]. Since only $\chi_{xx}(0)$ is allowed,
\begin{equation}\label{eq:theta_scaling}
    \chi_{xx}(\theta) = \chi_{xx}(0)\cos\theta, \qquad \chi_{zx}(\theta) = \chi_{xx}(0)\sin\theta,
\end{equation}
with all other components vanishing. Thus, tilting $\theta$ from $0^\circ$ to $90^\circ$ ($x$--$y$ cycloid, $\hat{\mathbf{n}} \parallel \hat{\mathbf{z}}$) continuously converts in-plane ($\chi_{xx}$) into out-of-plane ($\chi_{zx}$) spin accumulation [\cref{fig:model}(c)], while chirality reversal ($\theta \to \theta + \pi$, $\hat{\mathbf{n}} \to -\hat{\mathbf{n}}$) inverts $\mathbf{m}_i \times \mathbf{m}_j$ and flips the response sign, $\chi(\theta + \pi) = -\chi(\theta)$ [\cref{fig:model}(a,c)]. Similarly, a six-site $y$-propagating helix hosts $p_y$-wave splitting and an $E_y$-driven response selected by $[E\|M_x]$, with analogous trigonometric steering of $(\chi_{yy},\chi_{zy})$ in the $y$--$z$ plane (SM~\cite{supp} Sec.~S2, Fig.~S2).

These results establish a simple geometric principle for the nonrelativistic EE: the propagation vector, together with the crystal symmetry, selects the active electric-field components, the spin-plane orientation determines the direction of the induced spin, and the spin chirality controls the sign of the response. Such separation originates from the independence of spin and real-space rotations in the absence of SOC, raising the question of how SOC modifies these geometric selection rules in realistic helimagnets.

\subsection{Dependence of the Edelstein effect on spin-helix geometry} in monolayer \ch{NiI2}\label{subsec:nii2_symmetry}

\begin{figure*}[htb]
    \centering
    \includegraphics[width=\textwidth]{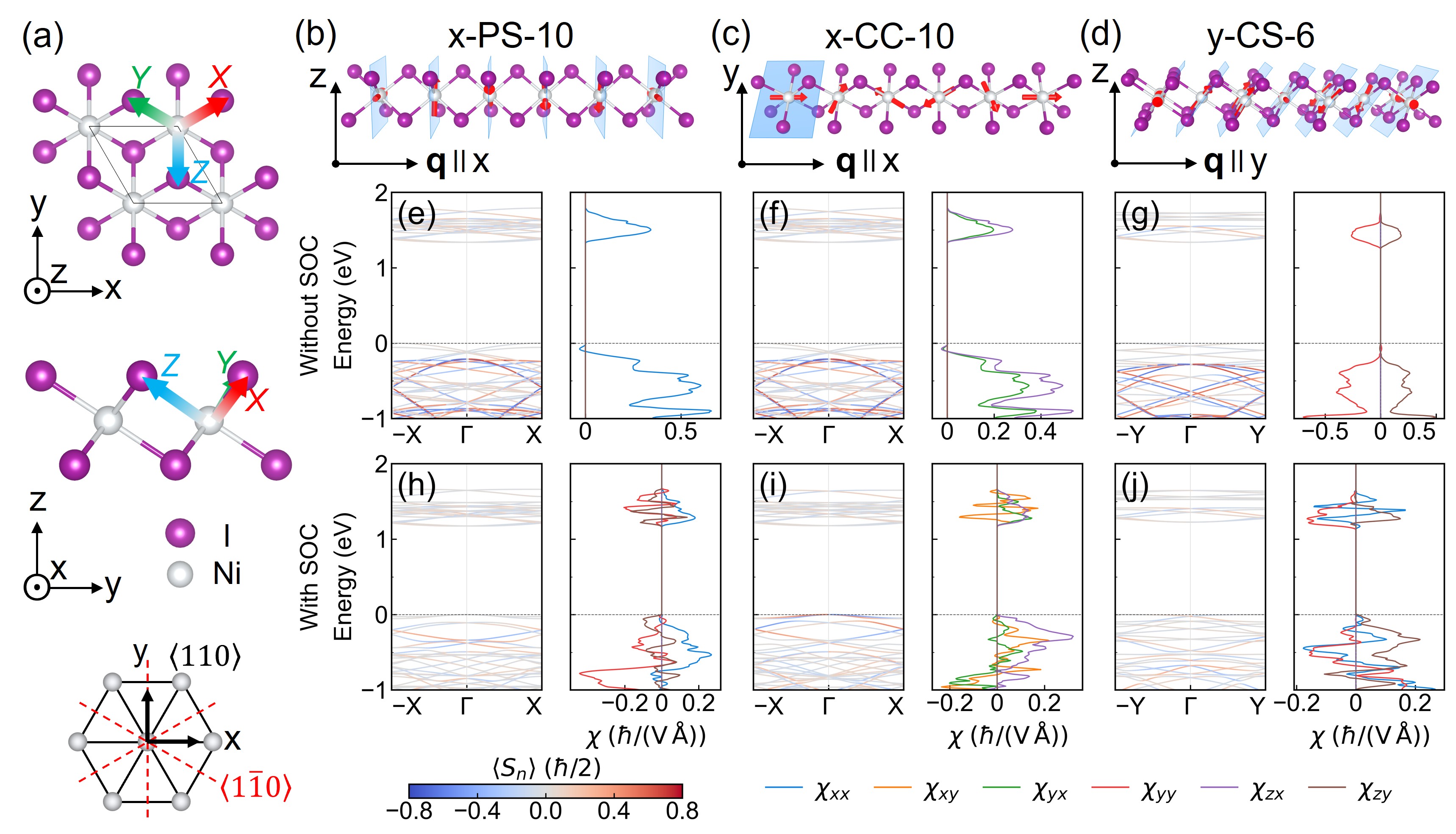}
\caption{\textbf{Crystal structure, candidate spin helices, electronic bands, and Edelstein tensors of monolayer \ch{NiI2}.} (a) Top ($x$--$y$, top) and side ($y$--$z$, middle) views of monolayer \ch{NiI2} showing the local Kitaev axes $X$, $Y$, and $Z$ (gray: \ch{Ni}; purple: \ch{I}), together with the in-plane crystallographic axes $x\parallel[100]$ (along $\langle 110\rangle$) and $y\parallel[120]$ (along $\langle 1\bar{1}0\rangle$) (bottom). (b--d) Schematics of the three commensurate helices with propagation vector $\mathbf{q}$ (red arrows: local \ch{Ni} magnetic moments; blue shaded planes: spin rotation planes). (b) x-PS-10 ($\mathbf{q}\parallel x$, $y$--$z$ spin plane), (c) x-CC-10 ($\mathbf{q}\parallel x$, canted spin plane containing $x$ and the Kitaev $Z$-axis), and (d) y-CS-6 ($\mathbf{q}\parallel y$, spin plane normal to the Kitaev $Z$-axis). (e--j) Spin-projected bands colored by $\langle S_n\rangle$ ($\hat{S}_n = \hat{\mathbf{n}}\cdot\hat{\ms}$) and $\mathcal{T}$-even Edelstein tensor components without SOC (e--g) and with SOC (h--j) for x-PS-10 (e,h), x-CC-10 (f,i), and y-CS-6 (g,j). The common energy axis is referenced to the valence band maximum ($E_{\mathrm{VBM}} = 0$) of each configuration.}
    \label{fig:bands_ee}
\end{figure*}

Having established the geometric principles governing the nonrelativistic EE, we now examine their manifestations and relativistic extensions in \ch{NiI2}. Monolayer \ch{NiI2} adopts a centrosymmetric 1T structure with point group $\bar{3}m$, where \ch{Ni^{2+}} ions within edge-sharing \ch{NiI6} octahedra form a triangular magnetic lattice [\cref{fig:bands_ee}(a)]. In the $\gamma = 120^\circ$ hexagonal setting, we define $x \parallel [100]$ (along $\langle 110\rangle$ nearest-neighbor \ch{Ni}--\ch{Ni} bonds), $y \parallel [120]$ (along $\langle 1\bar{1}0\rangle$), and $z$ normal to the layer. The local Kitaev $Z$-axis of the \ch{NiI6} octahedral frame $\{XYZ\}$ lies in the $y$--$z$ plane tilted by $\arctan\sqrt{2} \simeq 54.7^\circ$ from $+z$ (nearly along a \ch{Ni}--\ch{I} bond), and $X, Y$ follow by $C_{3z}$ rotation \cite{liRealisticSpinModel2023,liEffectsKitaevInteraction2024,panLongrangeMagnetoelectricityTypeII2026}.

In contrast to the isotropic model in \cref{subsec:minimal_model}, \ch{NiI2} exhibits pronounced SOC-induced magnetic anisotropy, including bond-dependent Kitaev exchange \cite{liRealisticSpinModel2023,liEffectsKitaevInteraction2024}, which contributes to the competition among different helical geometries. Accordingly, following Ref.~\cite{panLongrangeMagnetoelectricityTypeII2026}, we model three commensurate candidate spirals labeled by their number of \ch{Ni} sites [\cref{fig:bands_ee}(b--d)], with their $\mathbf{q}$, $\hat{\mathbf{n}}$, and reference moment directions $\mathbf{m}_1$ summarized in \cref{tab:symmetry} (supercell construction in SM~\cite{supp} Sec.~S3). Specifically, x-PS-10 is an $x$-propagating proper screw (wavelength $\lambda = 5a$) \cite{songEvidenceSinglelayerVan2022} with spins in the $y$--$z$ plane, whereas x-CC-10 is an $x$-propagating canted cycloid ($\lambda = 5a$) \cite{liuCompetingMultiferroicPhases2024,miaoSpinresolvedImagingAtomicscale2025,wangMicroscopicEvidenceSpinDriven2026} whose spin plane spans $x$ and the Kitaev $Z$-axis ($\hat{\mathbf{n}}$ tilted by $\simeq 35.3^\circ$ from $+z$ in the $y$--$z$ plane due to the Kitaev interaction). For comparison, y-CS-6 is a bulk-motivated $y$-propagating canted screw ($\lambda = 3\sqrt{3}a$) \cite{kuindersmaMagneticStructuralInvestigations1981,songEvidenceSinglelayerVan2022,liRealisticSpinModel2023} whose spin plane is normal to the Kitaev $Z$-axis ($\hat{\mathbf{n}}$ tilted by $\simeq 54.7^\circ$ from $+z$). These configurations provide a common material platform for examining how the propagation direction and spin-plane orientation govern the EE.

Before computing the electronic responses, we summarize the symmetry groups and allowed $\mathcal{T}$-even Edelstein tensors ($\delta\ms=\chi\mathbf{E}$) of the three helices in \cref{tab:symmetry}, as verified using FINDSPINGROUP \cite{yuIdentifyingOrientedSpin2026} and Symmetr \cite{zeleznySymmetrPythonPackage2026} (see SM~\cite{supp} Sec.~S1 for the general tensor transformation rules \cite{zeleznySpinorbitTorquesLocally2017,gonzalez-hernandezNonrelativisticTorqueEdelstein2024a,etxebarriaCrystalTensorProperties2025}). Because all three structures preserve $\mathcal{T}\boldsymbol{\tau}_{1/2}$, the $\mathcal{T}$-odd Edelstein response vanishes ($\chi^{\mathrm{odd}} = 0$) both without and with SOC. Without SOC, the general factorization $\chi^{\mathrm{even}} = \hat{\mathbf{n}}\otimes\boldsymbol{\eta}$ [Eq.~\eqref{eq:rank_one}] applies to all three configurations. For x-PS-10 and x-CC-10, the pure lattice twofold rotation $[E\|C_{2x}]$ requires $\boldsymbol{\eta}\parallel\hat{\mathbf{x}}$, whereas for y-CS-6, the pure lattice mirror $[E\|M_x]$ enforces $\eta_x = 0$, restricting the in-plane part of $\boldsymbol{\eta}$ to $\hat{\mathbf{y}}$. Together with their respective spin-plane normals, these constraints yield the tensor forms in \cref{tab:symmetry}, including the fixed component ratios $\chi_{zx}=\sqrt{2}\chi_{yx}$ for x-CC-10 and $\chi_{zy}=-\chi_{yy}/\sqrt{2}$ for y-CS-6.

Turning on SOC couples spin and lattice transformations and reduces the spin point groups to magnetic point groups (\cref{tab:symmetry}). Consequently, the active electric-field components and the induced spin direction are no longer independently constrained by lattice and spin symmetries. For the reference configurations in \cref{tab:symmetry}, x-PS-10 and y-CS-6 possess the twofold screw $\{C_{2x}\mid\boldsymbol{\tau}_{1/2}\}$ and the pure rotation $C_{2x}$, respectively, both yielding the magnetic point group $2.1'$. Under $C_{2x}$, $(E_x, E_y) \to (E_x, -E_y)$ and $(S_x, S_y, S_z) \to (S_x, -S_y, -S_z)$, allowing $\chi_{xx}$, $\chi_{yy}$, and $\chi_{zy}$. In contrast, x-CC-10 retains the mirror $M_x$, giving the magnetic point group $m.1'$. Because $M_x = \mathcal{P}C_{2x}$ (where $\mathcal{P}$ is spatial inversion) acts identically on axial $\ms$ but with opposite signs on polar $\mathbf{E}$, it permits $\chi_{yx}$, $\chi_{zx}$, and $\chi_{xy}$. Notably, despite sharing the same propagation vector, x-PS-10 and x-CC-10 possess complementary symmetry-allowed Edelstein tensors, providing a potential electrical fingerprint of their distinct spin-plane geometries (see Discussion and SM~\cite{supp} Sec.~S7).

To evaluate these symmetry-allowed responses quantitatively, we perform first-principles calculations for all three helices [\cref{fig:bands_ee}(e--j)]. Because pristine monolayer \ch{NiI2} is insulating, a dc Edelstein response requires carrier doping (e.g., via electrostatic gating or interfacial charge transfer), which we model by varying the Fermi level $E_F$. Across the doped energy range, the calculated Edelstein tensors are consistent with the selection rules in \cref{tab:symmetry}. Without SOC [\cref{fig:bands_ee}(e--g)], antisymmetric $p$-wave spin splitting appears along the respective propagation directions, while symmetry-protected spin-degenerate nodal lines occur at $k_x=0$ for the two $x$-propagating helices and $k_y=0$ for y-CS-6 [SM~\cite{supp} Figs.~S3(e), S4(e), and S5(a)]. As predicted by the nonrelativistic factorization in Eq.~\eqref{eq:rank_one}, the induced spin accumulation is aligned with the spin-plane normal in all three configurations, enabling an out-of-plane spin component through spin-plane canting even without SOC. Because the response is stronger in the valence bands, we focus on hole doping within $0.5$~eV below the valence band maximum ($E_{\mathrm{VBM}}$). Without SOC, the maximum absolute responses reach $\sim 0.54\,\hbar/(\mathrm{V\cdot\text{\AA}})$ for $\chi_{xx}$ in x-PS-10 [\cref{fig:bands_ee}(e)], $\sim 0.44\,\hbar/(\mathrm{V\cdot\text{\AA}})$ for $\chi_{zx}$ in x-CC-10 [\cref{fig:bands_ee}(f)], and $\sim 0.37\,\hbar/(\mathrm{V\cdot\text{\AA}})$ for $\chi_{yy}$ in y-CS-6 [\cref{fig:bands_ee}(g)].

Including SOC [\cref{fig:bands_ee}(h--j)] mixes the spin sectors and removes the spin-group protection of the nonrelativistic nodal lines, while preserving magnetic-symmetry degeneracies such as the $\mathcal{T}\boldsymbol{\tau}_{1/2}$-protected Kramers degeneracy at $\Gamma$. Relative to the nonrelativistic case, SOC lifts the rank-one constraint on the Edelstein tensor, allowing the induced spin to deviate from the spin-plane normal and its direction to depend on the electric-field orientation. Specifically, it relaxes the fixed component ratios in x-CC-10 and y-CS-6 and activates additional symmetry-allowed components: $\chi_{yy}$ and $\chi_{zy}$ for x-PS-10, $\chi_{xy}$ for x-CC-10, and $\chi_{xx}$ for y-CS-6. Although SOC reduces the maximum magnitudes within the same energy window, sizable responses persist, reaching $\sim 0.23\,\hbar/(\mathrm{V\cdot\text{\AA}})$ for $\chi_{xx}$ in x-PS-10 [\cref{fig:bands_ee}(h)], $\sim 0.32\,\hbar/(\mathrm{V\cdot\text{\AA}})$ for $\chi_{zx}$ in x-CC-10 [\cref{fig:bands_ee}(i)], and $\sim 0.22\,\hbar/(\mathrm{V\cdot\text{\AA}})$ for $\chi_{zy}$ in y-CS-6 [\cref{fig:bands_ee}(j)]. At the same broadening ($\Gamma=0.01$~eV), these area-normalized values are comparable in order of magnitude to that of metallic monolayer \ch{PtBi2} ($\simeq 0.54\,\hbar/(\mathrm{V\cdot\text{\AA}})$ at $E_F$) \cite{panTunableEdelsteinEffect2026} and, after dividing by an effective monolayer thickness of $6.65$~\AA\ [yielding $0.03\text{--}0.05\,\hbar/(\mathrm{V\cdot\text{\AA}^2})$ with SOC], to those of bulk $p$-wave \ch{CeNiAsO} and helical \ch{EuIn2As2} [$\sim 10^{-2}\text{--}10^{-1}\,\hbar/(\mathrm{V\cdot\text{\AA}^2})$] \cite{chakrabortyHighlyEfficientNonrelativistic2025,pariNonrelativisticLinearEdelstein2025}. While the absolute response magnitudes depend on the assumed disorder broadening, the symmetry-imposed tensor forms are independent of this parameter.

\subsection{Microscopic Fermi-surface origin of the Edelstein effect}

\begin{figure}[htb]
    \centering
    \includegraphics[width=0.48\textwidth]{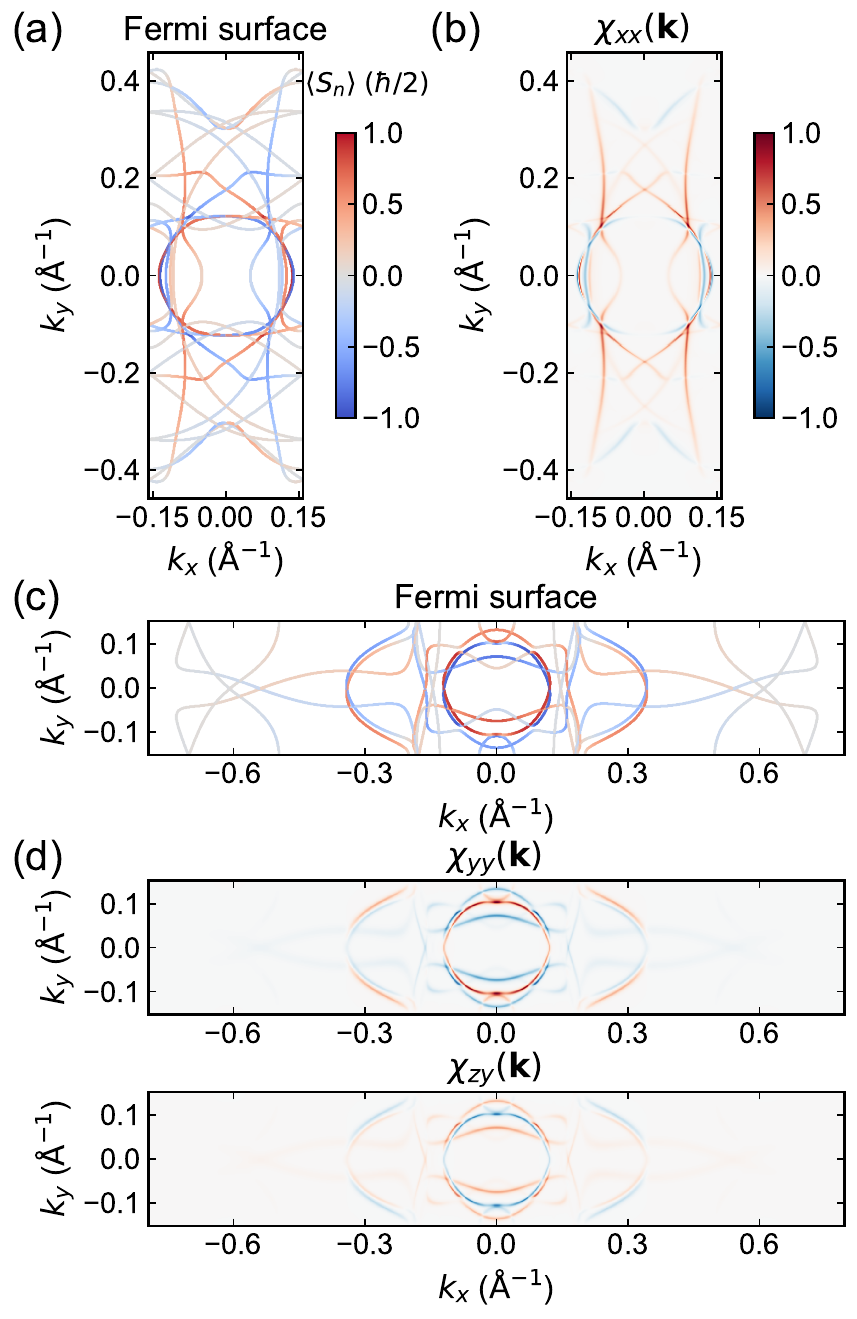}
    \caption{\textbf{Fermi contours and $\mathbf{k}$-resolved nonrelativistic Edelstein response in monolayer \ch{NiI2}} at $E_F= -0.5$~eV (without SOC). (a) Normal spin projection $\langle S_n\rangle$ on the Fermi contours and (b) $\chi_{xx}(E_F,\mathbf{k})$ for x-PS-10. (c) $\langle S_n\rangle$ [sharing the color bar of (a) in units of $\hbar/2$] and (d) $\chi_{yy}(E_F,\mathbf{k})$ (top) and $\chi_{zy}(E_F,\mathbf{k})$ (bottom) for y-CS-6. The $\chi_{ij}(E_F,\mathbf{k})$ distributions of each configuration are normalized to their maximum absolute value on $[-1, 1]$ and share the color bar in (b).}
    \label{fig:kresolved}
\end{figure}

While symmetry analysis determines the allowed components of the Edelstein tensor, their magnitudes and signs depend on spin-velocity correlations near the Fermi surface. In the small-broadening limit [Eq.~\eqref{eq:kubo_intra} in Methods], each Fermi-surface state $\ket{n\mathbf{k}}$ contributes with a weight proportional to $-\langle S_i\rangle_{n\mathbf{k}}\langle v_j\rangle_{n\mathbf{k}}$, where $\langle S_i\rangle_{n\mathbf{k}}$ and $\langle v_j\rangle_{n\mathbf{k}}=\hbar^{-1}\partial\epsilon_{n\mathbf{k}}/\partial k_j$ are the spin expectation value and group velocity. To elucidate how these correlations govern the net response and yield the nonrelativistic factorization in Eq.~\eqref{eq:rank_one}, we analyze the Fermi contours and $\mathbf{k}$-resolved response $\chi_{ij}(E_F,\mathbf{k})$ without SOC at $E_F=-0.5$~eV (\cref{fig:kresolved}). Here $\chi_{ij}(E_F,\mathbf{k})$ is evaluated from Eq.~\eqref{eq:kubo_even} at each $k$-point, such that $\chi_{ij}(E_F)=(1/N)\sum_{\mathbf{k}}\chi_{ij}(E_F,\mathbf{k})$, and plotted in normalized form.

For x-PS-10 [\cref{fig:kresolved}(a)], the spin-split Fermi contours are shifted along $k_x$. The spin projection $\langle S_x\rangle_{n\mathbf{k}}$ of symmetry-related states is odd under $k_x\to-k_x$ and even under $k_y\to-k_y$, as enforced by $[C_{2y}\|M_x]$ and $[E\|C_{2x}]$, respectively. This gives the $p_x$-wave texture and the spin-degenerate crossings along $k_x=0$. Under the same symmetries, $\langle v_x\rangle_{n\mathbf{k}}$ is odd in $k_x$ and even in $k_y$, whereas $\langle v_y\rangle_{n\mathbf{k}}$ exhibits the opposite parity. Consequently, the spin-velocity correlations make $\chi_{xx}(E_F,\mathbf{k})$ even in both $k_x$ and $k_y$ [\cref{fig:kresolved}(b)], while $\chi_{xy}(E_F,\mathbf{k})$ is odd in both and integrates to zero. Unlike the symmetry-enforced cancellation of $\chi_{xy}$, the magnitude and sign of $\chi_{xx}$ are determined by the competition between positive (red) and negative (blue) contributions in momentum space, yielding a positive net response at this Fermi level, consistent with \cref{fig:bands_ee}(e).

\begin{figure*}[htbp]
    \centering
    \includegraphics[width=0.98\textwidth]{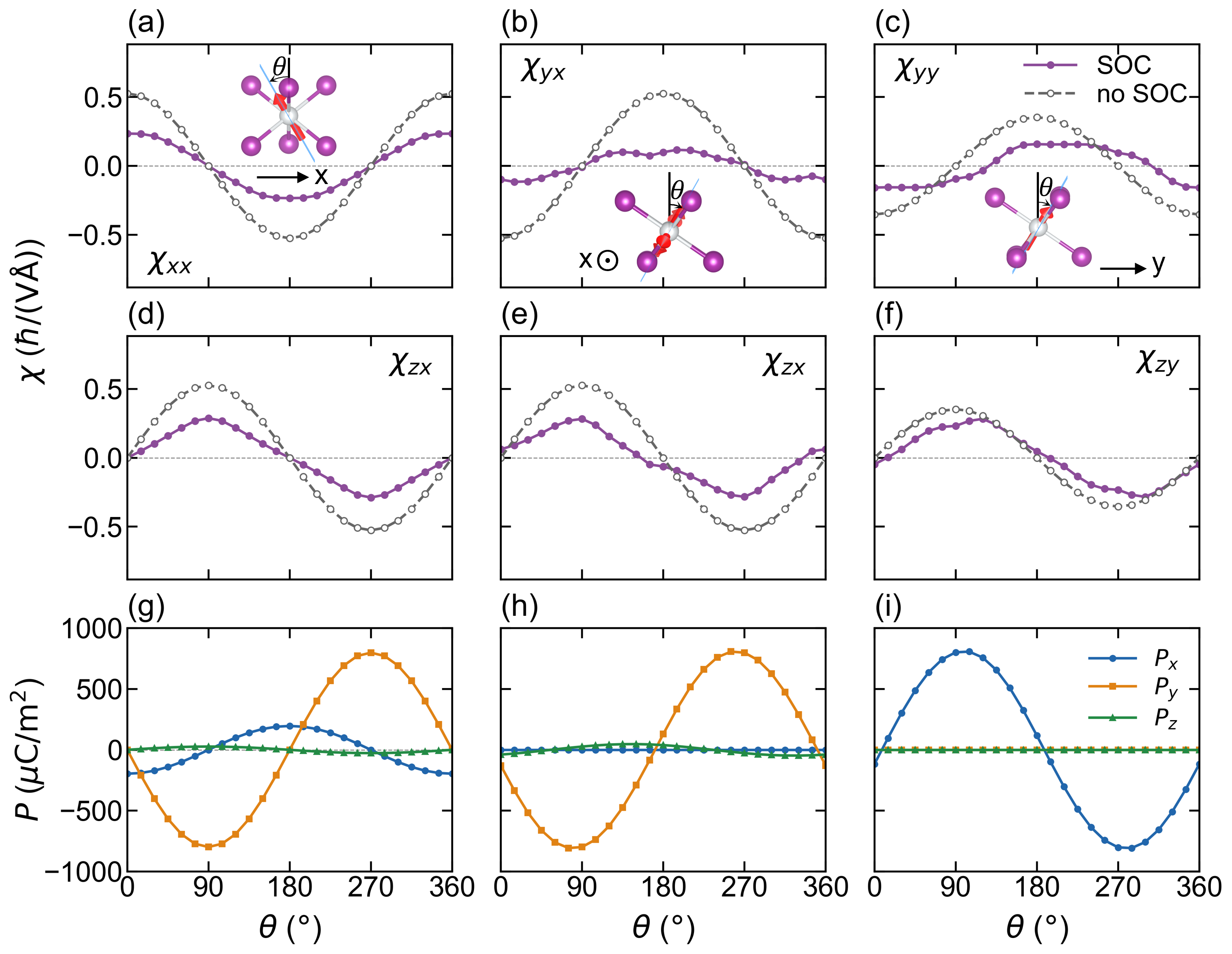}
    \caption{\textbf{Spin-plane-angle dependence of the $\mathcal{T}$-even Edelstein tensor and ferroelectric polarization in monolayer \ch{NiI2}.} Columns from left to right correspond to the x-PS-10 (a,d,g), x-CC-10 (b,e,h), and y-CS-6 (c,f,i) rotation paths. (a--f) Comparison of the $\mathcal{T}$-even Edelstein tensor components with SOC (solid purple lines) and without SOC (dashed gray lines) over $\theta \in [0^\circ, 360^\circ]$ at $E_F = -0.5$~eV; insets in (a--c) show the crystal side views and $\theta$ definitions. (g--i) Spin-induced ferroelectric polarization $P_x$, $P_y$, and $P_z$ (with SOC, undoped state) along the same rotation paths.}
    \label{fig:plane_rotation}
\end{figure*}

Rotating the spin plane to x-CC-10 preserves the normal spin texture $\langle S_n\rangle_{n\mathbf{k}}$ and the underlying spin-velocity correlations. The $\mathbf{k}$-resolved response thus factorizes as $\chi_{ij}(E_F,\mathbf{k})=n_i\eta_j(E_F,\mathbf{k})$, allowing global spin rotations to redistribute the response of \cref{fig:kresolved}(b) among different spin components. Analogously, y-CS-6 exhibits a $p_y$-wave texture [\cref{fig:kresolved}(c)]. Here $\chi_{yy}(E_F,\mathbf{k})$ and $\chi_{zy}(E_F,\mathbf{k})=-\chi_{yy}(E_F,\mathbf{k})/\sqrt{2}$ [\cref{fig:kresolved}(d)] are even in both $k_x$ and $k_y$ and integrate to $\chi_{yy}<0$ and $\chi_{zy}>0$, matching \cref{fig:bands_ee}(g). These results demonstrate that the nonrelativistic geometric separation already manifests at the momentum-resolved level. SOC, in contrast, can modify the spin-velocity correlations and allow additional response channels (SM~\cite{supp} Sec.~S4).

\subsection{Dependence of the Edelstein tensor on spin-plane orientation and chirality}

Having analyzed the three fixed reference helices, we now examine how continuously rotating the spin plane and reversing the spin chirality govern the Edelstein response in monolayer \ch{NiI2}. In \cref{fig:plane_rotation}, we rotate the spin plane at fixed $\mathbf q$ via a global spin rotation $R_{\mathbf m_1}(-\theta)$ ($\theta \in [0^\circ, 360^\circ]$) about the reference moment direction $\mathbf m_1$ [\cref{fig:plane_rotation}(a--c), insets]. On the x-PS-10 path, $\mathbf m_1=\hat{\mathbf y}$ and $\hat{\mathbf n}(\theta)=(\cos\theta,0,\sin\theta)$, connecting the proper screw at $0^\circ$ to the $x$--$y$ cycloid at $90^\circ$. On the x-CC-10 and y-CS-6 paths, $\mathbf m_1=\hat{\mathbf x}$ and $\hat{\mathbf n}(\theta)=(0,-\cos\theta,\sin\theta)$, passing through the reference states of \cref{tab:symmetry} at $\theta\simeq125.3^\circ$ and $35.3^\circ$, respectively. Without SOC, this rotation rigidly transforms the Edelstein tensor as $\chi(\theta)=R_{\mathbf m_1}(-\theta)\chi(0)$ [Eq.~\eqref{eq:spin_rot}], so the nonrelativistic components evaluated at $E_F = -0.5$~eV follow the Cartesian projections of $\hat{\mathbf n}(\theta)$ [dashed curves in \cref{fig:plane_rotation}(a--f)].

Turning on SOC couples the magnetic moments to the lattice, so continuous spin-plane rotation no longer acts as a simple rigid transformation of $\chi$. Instead, $\chi(\theta)$ is governed by the magnetic symmetries along each path [solid curves in \cref{fig:plane_rotation}(a--f); see SM~\cite{supp} Sec.~S5 and Figs.~S7--S9 for all six components]. On the x-PS-10 path, the twofold screw $\{C_{2x}\mid\boldsymbol{\tau}_{1/2}\}$ maps $\theta$ to $-\theta$, imposing $\chi_{xx}(-\theta)=\chi_{xx}(\theta)$ (with zeros at $90^\circ$ and $270^\circ$ enforced by $\{M_x\mid\boldsymbol{\tau}_{1/2}\}$) and $\chi_{zx}(-\theta)=-\chi_{zx}(\theta)$ (vanishing at $0^\circ$ and $180^\circ$) [\cref{fig:plane_rotation}(a,d)]. Conversely, $M_x$ in x-CC-10 and $C_{2x}$ in y-CS-6 hold throughout the scan, preserving their $m.1'$ and $2.1'$ tensor forms at all $\theta$. Beyond modifying the symmetry constraints, SOC causes clear anharmonic and directional deviations from the nonrelativistic trigonometric profiles [\cref{fig:plane_rotation}(a--f)], distorting the angular waveforms and reorienting the induced spin away from $\hat{\mathbf n}$. For example, $\chi_{yx}(\theta)$ in x-CC-10 departs from a single cosine harmonic with local dips in magnitude near $\theta=0^\circ$ and $180^\circ$ [\cref{fig:plane_rotation}(b)], while $\chi_{zx}$ remains finite at $\theta=0^\circ$, where the spin-plane normal has no $z$ component [\cref{fig:plane_rotation}(e)]. On the y-CS-6 path, the maximum of $\chi_{zy}$ shifts away from $90^\circ$ [\cref{fig:plane_rotation}(f)].

Unlike continuous spin-plane rotations, chirality reversal remains governed by spatial inversion even with SOC. For the centrosymmetric parent crystal of \ch{NiI2} and the reference phase $\varphi_0=0$ adopted here, increasing $\theta$ by $180^\circ$ leaves the spin plane unchanged while inverting the helical winding ($\hat{\mathbf n}\to -\hat{\mathbf n}$), mapping the configuration at $\theta$ onto its inversion partner at $\theta+\pi$. Since $\chi$ is odd under spatial inversion, it obeys $\chi(\theta+\pi)=-\chi(\theta)$ both without and with SOC, as confirmed across all three rotation paths in \cref{fig:plane_rotation}(a--f) (and SM~\cite{supp} Figs.~S7--S9).

Finally, to explore the possibility of electrically controlling the chirality-dependent Edelstein response, we examine the spin-induced ferroelectric polarization $\mathbf P$ along the same rotation paths [\cref{fig:plane_rotation}(g--i)]. Without SOC, combining spatial inversion with the $180^\circ$ spin-plane rotation $R_{\mathbf m_1}(\pi)$ restores the helix, forcing $\mathbf P$ to vanish while still allowing an Edelstein response along $\hat{\mathbf n}$. With SOC, spin-lattice coupling generates a finite $\mathbf P$ \cite{katsuraSpinCurrentMagnetoelectric2005,xiangGeneralTheoryFerroelectric2011}, reaching up to $\sim 800\,\mu\mathrm{C/m^2}$ along the three paths. Specifically, $C_{2x}$ confines $\mathbf P$ to the $x$ axis ($\theta=0^\circ, 180^\circ$ on x-PS-10 and throughout y-CS-6) [\cref{fig:plane_rotation}(g,i)], whereas $M_x$ restricts it to the $y$--$z$ plane ($\theta=90^\circ, 270^\circ$ on x-PS-10 and throughout x-CC-10) [\cref{fig:plane_rotation}(g,h)]. Because $\mathbf P$ is likewise odd under spatial inversion, the inversion-related helices exhibit simultaneous reversal of the ferroelectric polarization and Edelstein tensor: $\mathbf P(\theta+\pi)=-\mathbf P(\theta)$ and $\chi(\theta+\pi)=-\chi(\theta)$. This symmetry-enforced correlation suggests a route toward electrical reversal of the Edelstein response by switching between opposite multiferroic domains.

\section{Discussion}

Because realistic spin helices in \ch{NiI2} are generally incommensurate and need not be pinned to a high-symmetry initial phase ($\varphi_0=0$), we verified the robustness of our results against variations in both the commensurate period ($N_{\mathrm{Ni}}=8,9,10$ for x-PS/x-CC and $6,7,8$ for y-CS; SM~\cite{supp} Sec.~S3, Figs.~S3--S5, and Table~S1) and the initial phase $\varphi_0$ (SM~\cite{supp} Sec.~S6, Figs.~S10--S12). Across all tested periods and phases, the $p$-wave spin splitting and primary $\mathcal{T}$-even Edelstein responses remain qualitatively unchanged. Without SOC, the rank-one factorization in Eq.~\eqref{eq:rank_one} holds for both even and odd $N_{\mathrm{Ni}}$, and the Edelstein tensor is strictly independent of $\varphi_0$. With SOC, the absence of $\mathcal{T}\boldsymbol{\tau}_{1/2}$ in odd-$N_{\mathrm{Ni}}$ cells allows a $\mathcal{T}$-odd response [$\lesssim 1\times 10^{-2}\,\hbar/(\mathrm{V\cdot\text{\AA}})$ down to $E_F = -0.5$~eV], while generic $\varphi_0$ values break $M_x$ or $C_{2x}$ in x-CC-10 and y-CS-6 (unlike x-PS-10, which preserves $\{C_{2x}\mid\boldsymbol{\tau}_{1/2}\}$ for all $\varphi_0$) to permit additional $\mathcal{T}$-even components [$\lesssim 4\times 10^{-3}\,\hbar/(\mathrm{V\cdot\text{\AA}})$ at $E_F = -0.5$~eV]. These additional contributions remain substantially smaller than the dominant $\mathcal{T}$-even response in our calculations, indicating that the tensor forms in \cref{tab:symmetry} provide a useful description of the leading response beyond the reference configurations. Moreover, because the helical period in \ch{NiI2} is governed by competing exchange interactions that can be tuned by strain or pressure \cite{ghojavandStraintunableMagneticMagnonic2024,kapeghianEffectsPressureElectronic2024,liuSurprisingPressureinducedMagnetic2025}, commensurate spin helices themselves may become accessible under appropriate conditions.

The distinct Edelstein tensor forms also provide potential electrical fingerprints of the underlying magnetic order (SM~\cite{supp} Sec.~S7, Fig.~S13). With SOC, the complementary $2.1'$ (x-PS-10, y-CS-6) and $m.1'$ (x-CC-10) symmetries rotate the angular lobes of the corresponding spin-response components by $90^\circ$. In particular, for an in-plane electric field $\mathbf{E}=E(\cos\phi,\sin\phi,0)$, the out-of-plane spin accumulation follows $\delta S_z=\chi_{zy}E\sin\phi$ in x-PS-10 and $\delta S_z=\chi_{zx}E\cos\phi$ in x-CC-10. Thus, $|\delta S_z|$ peaks at $\mathbf{E}\perp\mathbf{q}$ in x-PS-10 versus $\mathbf{E}\parallel\mathbf{q}$ in x-CC-10. Angle-resolved spin measurements on a single domain with known $\mathbf{q}$ \cite{wangMicroscopicEvidenceSpinDriven2026,sternCurrentInducedPolarizationSpin2006} could therefore distinguish the competing spin-plane geometries, while sign-sensitive measurements of the spin accumulation could track switching between inversion-related chiral domains.

Because the nonrelativistic factorization in Eq.~\eqref{eq:rank_one} follows from spin symmetry rather than microscopic model parameters, its geometric relations are not restricted to \ch{NiI2}. Our first-principles calculations for lighter monolayer \ch{NiCl2} (SM~\cite{supp} Sec.~S8, Fig.~S14), where spiral order can be stabilized by strain \cite{ghojavandStraintunableMagneticMagnonic2024}, show that the exchange-driven components $\chi_{xx}(\theta)$ and $\chi_{zx}(\theta)$ closely follow the $(\cos\theta,\sin\theta)$ scaling of Eq.~\eqref{eq:theta_scaling} even with SOC, while the SOC-induced components remain subdominant. This demonstrates that the nonrelativistic geometric relations can remain a useful approximation in realistic helimagnets with finite SOC. Together with the magnetic-symmetry constraints that persist at stronger SOC, our geometric framework provides a starting point for investigating the EE in other spiral multiferroics \cite{liuSpinChiralityDrivenMultiferroicityVan2024} such as \ch{NiBr2} \cite{amorosoSpontaneousSkyrmionicLattice2020a,yuMicroscopicOriginMagnetoferroelectricity2025} and \ch{MnI2} \cite{xiangGeneralTheoryFerroelectric2011}, as well as metallic $p$-wave magnets \cite{pariNonrelativisticLinearEdelstein2025,yamadaMetallicPwaveMagnet2025,chengEvidencePwaveMagnetism2026} and helimagnet proximity heterostructures \cite{chenDesigningSpintexturedFlat2022,chyczewskiInterfacialMagnetotransportNiI22026}.

In summary, we have established how the propagation vector, spin-plane orientation, and chirality govern the EE in coplanar helical $p$-wave magnets. Without SOC, the Edelstein tensor factorizes into a form of at most rank one, separating the electric-field selection rules from the induced-spin axis along the spin-plane normal. SOC can modify these geometric relations by allowing additional tensor components, while inversion-related helices in centrosymmetric crystals exhibit simultaneous reversal of the Edelstein tensor and spin-induced ferroelectric polarization. In doped monolayer \ch{NiI2}, competing helical phases yield sizable responses with distinct tensor forms. Our findings establish a general geometric framework for understanding and controlling charge-to-spin conversion in helical magnets, with implications for electrical identification of magnetic order and electrically switchable spin responses in spiral multiferroics.

\section{Methods}

\subsection{First-principles calculations}

First-principles density functional theory (DFT) calculations were performed in the Vienna \textit{Ab initio} Simulation Package (\textsc{vasp}) \cite{kresseEfficientIterativeSchemes1996} using the projector augmented-wave method \cite{blochlProjectorAugmentedwaveMethod1994} within the Perdew--Burke--Ernzerhof generalized gradient approximation \cite{perdewGeneralizedGradientApproximation1996}. Correlations in \ch{Ni}-$3d$ orbitals were treated with the DFT+$U$ approach \cite{liechtensteinDensityfunctionalTheoryStrong1995}, using $U=4.2$~eV and $J=0.8$~eV \cite{liuCompetingMultiferroicPhases2024,panLongrangeMagnetoelectricityTypeII2026}. The plane-wave cutoff was $400$~eV, and the electronic convergence threshold was $10^{-7}$~eV. We used an in-plane lattice constant $a=3.96$~\AA\ and a $20$~\AA\ vacuum region. Noncollinear calculations constrained the magnetic-moment directions to the prescribed coplanar helices. \Cref{subsec:nii2_symmetry} and \cref{tab:symmetry} specify the three reference helices, and SM~\cite{supp} Sec.~S3 gives the supercell construction for all periods studied.

DFT $k$-point meshes were generated using VASPKIT \cite{wangVASPKITUserfriendlyInterface2021} for a target spacing of approximately $0.02\times2\pi/\text{\AA}$: $3\times7\times1$ for x-PS-10 and x-CC-10; $16\times3\times1$ for y-CS-6. The ferroelectric polarization calculated by the Berry phase approach \cite{king-smithTheoryPolarizationCrystalline1993} was expressed using an effective monolayer thickness of $6.65$~\AA\ \cite{panLongrangeMagnetoelectricityTypeII2026}.

\subsection{Linear response calculations}

We constructed maximally localized Wannier functions using \ch{Ni}-$3d$ and \ch{I}-$5p$ projections in \textsc{wannier90} \cite{pizziWannier90CommunityCode2020}. Both the integrated and $\mathbf{k}$-resolved EE tensors were computed with \textsc{linres} \cite{ZeleznyjWannierlinearresponseBitbucket,zeleznySpinorbitTorquesLocally2017} using the Kubo formula. We define $\delta S_i=\chi_{ij}E_j$, where $\delta S_i$ is the induced 2D spin density (spin angular momentum per unit area), and $\chi_{ij}$ is reported in units of $\hbar/(\mathrm{V\cdot\text{\AA}})$. The component even under time reversal is \cite{freimuthSpinorbitTorquesCo2014,huSpinHallEdelstein2025,chakrabortyHighlyEfficientNonrelativistic2025}
\begin{multline}\label{eq:kubo_even}
    \chi_{ij}^{\mathrm{even}} = -\frac{e\hbar}{\pi N A_c}\sum_{\mathbf{k},m,n} \\[4pt]
    \times \frac{\Gamma^2\,\mathrm{Re}\bigl(\mel*{n\mathbf{k}}{\hat{S}_i}{m\mathbf{k}}\mel*{m\mathbf{k}}{\hat{v}_j}{n\mathbf{k}}\bigr)}{[(E_F - \epsilon_{n\mathbf{k}})^2 + \Gamma^2]\,[(E_F - \epsilon_{m\mathbf{k}})^2 + \Gamma^2]},
\end{multline}
where $e>0$ is the elementary charge, $N$ is the number of sampled $k$-points, $A_c$ is the in-plane area of the magnetic supercell, $E_F$ is the Fermi level, and $\epsilon_{n\mathbf{k}}$ is the energy of band $n$ at $\mathbf k$. The spin and velocity operators are $\hat S_i=(\hbar/2)\sigma_i$ and $\hat v_j=\hbar^{-1}\partial H(\mathbf k)/\partial k_j$. For both the model and material calculations we used a disorder broadening $\Gamma=0.01$~eV. In the small-broadening limit, the leading intraband contribution is \cite{freimuthSpinorbitTorquesCo2014,panMultistateManipulationChargespin2026}
\begin{equation}\label{eq:kubo_intra}
\begin{aligned}
    &\chi_{ij}^{\mathrm{even}} \simeq -\frac{e\hbar}{2\Gamma N A_c}\sum_{\mathbf{k},n}\delta(\epsilon_{n\mathbf{k}} - E_F) \\[2pt]
    &\quad \times \mel*{n\mathbf{k}}{\hat{S}_i}{n\mathbf{k}}\mel*{n\mathbf{k}}{\hat{v}_j}{n\mathbf{k}}.
\end{aligned}
\end{equation}
For odd-site supercells with SOC, we also evaluated the $\mathcal T$-odd response using Eq.~(S2) of SM~\cite{supp}. The $k$-point meshes had a spacing of $0.0005\times2\pi/\text{\AA}$ (see SM~\cite{supp} Sec.~S9).

\section*{Acknowledgments}
This work is supported by the National Key R\&D Program of China (Grant No.~2023YFA1406400).


\begin{thebibliography}{67}%
\makeatletter
\providecommand \@ifxundefined [1]{%
 \@ifx{#1\undefined}
}%
\providecommand \@ifnum [1]{%
 \ifnum #1\expandafter \@firstoftwo
 \else \expandafter \@secondoftwo
 \fi
}%
\providecommand \@ifx [1]{%
 \ifx #1\expandafter \@firstoftwo
 \else \expandafter \@secondoftwo
 \fi
}%
\providecommand \natexlab [1]{#1}%
\providecommand \enquote  [1]{``#1''}%
\providecommand \bibnamefont  [1]{#1}%
\providecommand \bibfnamefont [1]{#1}%
\providecommand \citenamefont [1]{#1}%
\providecommand \href@noop [0]{\@secondoftwo}%
\providecommand \href [0]{\begingroup \@sanitize@url \@href}%
\providecommand \@href[1]{\@@startlink{#1}\@@href}%
\providecommand \@@href[1]{\endgroup#1\@@endlink}%
\providecommand \@sanitize@url [0]{\catcode `\\12\catcode `\$12\catcode `\&12\catcode `\#12\catcode `\^12\catcode `\_12\catcode `\%12\relax}%
\providecommand \@@startlink[1]{}%
\providecommand \@@endlink[0]{}%
\providecommand \url  [0]{\begingroup\@sanitize@url \@url }%
\providecommand \@url [1]{\endgroup\@href {#1}{\urlprefix }}%
\providecommand \urlprefix  [0]{URL }%
\providecommand \Eprint [0]{\href }%
\providecommand \doibase [0]{https://doi.org/}%
\providecommand \selectlanguage [0]{\@gobble}%
\providecommand \bibinfo  [0]{\@secondoftwo}%
\providecommand \bibfield  [0]{\@secondoftwo}%
\providecommand \translation [1]{[#1]}%
\providecommand \BibitemOpen [0]{}%
\providecommand \bibitemStop [0]{}%
\providecommand \bibitemNoStop [0]{.\EOS\space}%
\providecommand \EOS [0]{\spacefactor3000\relax}%
\providecommand \BibitemShut  [1]{\csname bibitem#1\endcsname}%
\let\auto@bib@innerbib\@empty
\bibitem [{\citenamefont {Hayami}\ \emph {et~al.}(2020)\citenamefont {Hayami}, \citenamefont {Yanagi},\ and\ \citenamefont {Kusunose}}]{hayamiSpontaneousAntisymmetricSpin2020}%
  \BibitemOpen
  \bibfield  {author} {\bibinfo {author} {\bibfnamefont {S.}~\bibnamefont {Hayami}}, \bibinfo {author} {\bibfnamefont {Y.}~\bibnamefont {Yanagi}},\ and\ \bibinfo {author} {\bibfnamefont {H.}~\bibnamefont {Kusunose}},\ }\bibfield  {title} {\bibinfo {title} {Spontaneous antisymmetric spin splitting in noncollinear antiferromagnets without spin-orbit coupling},\ }\href {https://doi.org/10.1103/PhysRevB.101.220403} {\bibfield  {journal} {\bibinfo  {journal} {Phys. Rev. B}\ }\textbf {\bibinfo {volume} {101}},\ \bibinfo {pages} {220403} (\bibinfo {year} {2020})}\BibitemShut {NoStop}%
\bibitem [{\citenamefont {Šmejkal}\ \emph {et~al.}(2022{\natexlab{a}})\citenamefont {Šmejkal}, \citenamefont {Sinova},\ and\ \citenamefont {Jungwirth}}]{smejkalConventionalFerromagnetismAntiferromagnetism2022}%
  \BibitemOpen
  \bibfield  {author} {\bibinfo {author} {\bibfnamefont {L.}~\bibnamefont {Šmejkal}}, \bibinfo {author} {\bibfnamefont {J.}~\bibnamefont {Sinova}},\ and\ \bibinfo {author} {\bibfnamefont {T.}~\bibnamefont {Jungwirth}},\ }\bibfield  {title} {\bibinfo {title} {Beyond conventional ferromagnetism and antiferromagnetism: A phase with nonrelativistic spin and crystal rotation symmetry},\ }\href {https://doi.org/10.1103/PhysRevX.12.031042} {\bibfield  {journal} {\bibinfo  {journal} {Phys. Rev. X}\ }\textbf {\bibinfo {volume} {12}},\ \bibinfo {pages} {031042} (\bibinfo {year} {2022}{\natexlab{a}})}\BibitemShut {NoStop}%
\bibitem [{\citenamefont {Šmejkal}\ \emph {et~al.}(2022{\natexlab{b}})\citenamefont {Šmejkal}, \citenamefont {Sinova},\ and\ \citenamefont {Jungwirth}}]{smejkalEmergingResearchLandscape2022}%
  \BibitemOpen
  \bibfield  {author} {\bibinfo {author} {\bibfnamefont {L.}~\bibnamefont {Šmejkal}}, \bibinfo {author} {\bibfnamefont {J.}~\bibnamefont {Sinova}},\ and\ \bibinfo {author} {\bibfnamefont {T.}~\bibnamefont {Jungwirth}},\ }\bibfield  {title} {\bibinfo {title} {Emerging research landscape of altermagnetism},\ }\href {https://doi.org/10.1103/PhysRevX.12.040501} {\bibfield  {journal} {\bibinfo  {journal} {Phys. Rev. X}\ }\textbf {\bibinfo {volume} {12}},\ \bibinfo {pages} {040501} (\bibinfo {year} {2022}{\natexlab{b}})}\BibitemShut {NoStop}%
\bibitem [{\citenamefont {Cai}\ \emph {et~al.}(2026)\citenamefont {Cai}, \citenamefont {Wu},\ and\ \citenamefont {Pan}}]{caiReversibleNonrelativisticMagnon2026b}%
  \BibitemOpen
  \bibfield  {author} {\bibinfo {author} {\bibfnamefont {H.}~\bibnamefont {Cai}}, \bibinfo {author} {\bibfnamefont {J.}~\bibnamefont {Wu}},\ and\ \bibinfo {author} {\bibfnamefont {W.}~\bibnamefont {Pan}},\ }\bibfield  {title} {\bibinfo {title} {Reversible nonrelativistic magnon spin transport in ferroelastic altermagnets},\ }\href {https://doi.org/10.1103/sq14-bc56} {\bibfield  {journal} {\bibinfo  {journal} {Phys. Rev. B}\ }\textbf {\bibinfo {volume} {114}},\ \bibinfo {pages} {254423} (\bibinfo {year} {2026})}\BibitemShut {NoStop}%
\bibitem [{\citenamefont {Liu}\ \emph {et~al.}(2022)\citenamefont {Liu}, \citenamefont {Li}, \citenamefont {Han}, \citenamefont {Wan},\ and\ \citenamefont {Liu}}]{liuSpinGroupSymmetryMagnetic2022}%
  \BibitemOpen
  \bibfield  {author} {\bibinfo {author} {\bibfnamefont {P.}~\bibnamefont {Liu}}, \bibinfo {author} {\bibfnamefont {J.}~\bibnamefont {Li}}, \bibinfo {author} {\bibfnamefont {J.}~\bibnamefont {Han}}, \bibinfo {author} {\bibfnamefont {X.}~\bibnamefont {Wan}},\ and\ \bibinfo {author} {\bibfnamefont {Q.}~\bibnamefont {Liu}},\ }\bibfield  {title} {\bibinfo {title} {Spin-group symmetry in magnetic materials with negligible spin-orbit coupling},\ }\href {https://doi.org/10.1103/PhysRevX.12.021016} {\bibfield  {journal} {\bibinfo  {journal} {Phys. Rev. X}\ }\textbf {\bibinfo {volume} {12}},\ \bibinfo {pages} {021016} (\bibinfo {year} {2022})}\BibitemShut {NoStop}%
\bibitem [{\citenamefont {Xiao}\ \emph {et~al.}(2024)\citenamefont {Xiao}, \citenamefont {Zhao}, \citenamefont {Li}, \citenamefont {Shindou},\ and\ \citenamefont {Song}}]{xiaoSpinSpaceGroups2024}%
  \BibitemOpen
  \bibfield  {author} {\bibinfo {author} {\bibfnamefont {Z.}~\bibnamefont {Xiao}}, \bibinfo {author} {\bibfnamefont {J.}~\bibnamefont {Zhao}}, \bibinfo {author} {\bibfnamefont {Y.}~\bibnamefont {Li}}, \bibinfo {author} {\bibfnamefont {R.}~\bibnamefont {Shindou}},\ and\ \bibinfo {author} {\bibfnamefont {Z.-D.}\ \bibnamefont {Song}},\ }\bibfield  {title} {\bibinfo {title} {Spin space groups: Full classification and applications},\ }\href {https://doi.org/10.1103/PhysRevX.14.031037} {\bibfield  {journal} {\bibinfo  {journal} {Phys. Rev. X}\ }\textbf {\bibinfo {volume} {14}},\ \bibinfo {pages} {031037} (\bibinfo {year} {2024})}\BibitemShut {NoStop}%
\bibitem [{\citenamefont {Chen}\ \emph {et~al.}(2024)\citenamefont {Chen}, \citenamefont {Ren}, \citenamefont {Zhu}, \citenamefont {Yu}, \citenamefont {Zhang}, \citenamefont {Liu}, \citenamefont {Li}, \citenamefont {Liu}, \citenamefont {Li},\ and\ \citenamefont {Liu}}]{chenEnumerationRepresentationTheory2024}%
  \BibitemOpen
  \bibfield  {author} {\bibinfo {author} {\bibfnamefont {X.}~\bibnamefont {Chen}}, \bibinfo {author} {\bibfnamefont {J.}~\bibnamefont {Ren}}, \bibinfo {author} {\bibfnamefont {Y.}~\bibnamefont {Zhu}}, \bibinfo {author} {\bibfnamefont {Y.}~\bibnamefont {Yu}}, \bibinfo {author} {\bibfnamefont {A.}~\bibnamefont {Zhang}}, \bibinfo {author} {\bibfnamefont {P.}~\bibnamefont {Liu}}, \bibinfo {author} {\bibfnamefont {J.}~\bibnamefont {Li}}, \bibinfo {author} {\bibfnamefont {Y.}~\bibnamefont {Liu}}, \bibinfo {author} {\bibfnamefont {C.}~\bibnamefont {Li}},\ and\ \bibinfo {author} {\bibfnamefont {Q.}~\bibnamefont {Liu}},\ }\bibfield  {title} {\bibinfo {title} {Enumeration and representation theory of spin space groups},\ }\href {https://doi.org/10.1103/PhysRevX.14.031038} {\bibfield  {journal} {\bibinfo  {journal} {Phys. Rev. X}\ }\textbf {\bibinfo {volume} {14}},\ \bibinfo {pages} {031038} (\bibinfo {year} {2024})}\BibitemShut {NoStop}%
\bibitem [{\citenamefont {Jiang}\ \emph {et~al.}(2024)\citenamefont {Jiang}, \citenamefont {Song}, \citenamefont {Zhu}, \citenamefont {Fang}, \citenamefont {Weng}, \citenamefont {Liu}, \citenamefont {Yang},\ and\ \citenamefont {Fang}}]{jiangEnumerationSpinSpaceGroups2024}%
  \BibitemOpen
  \bibfield  {author} {\bibinfo {author} {\bibfnamefont {Y.}~\bibnamefont {Jiang}}, \bibinfo {author} {\bibfnamefont {Z.}~\bibnamefont {Song}}, \bibinfo {author} {\bibfnamefont {T.}~\bibnamefont {Zhu}}, \bibinfo {author} {\bibfnamefont {Z.}~\bibnamefont {Fang}}, \bibinfo {author} {\bibfnamefont {H.}~\bibnamefont {Weng}}, \bibinfo {author} {\bibfnamefont {Z.-X.}\ \bibnamefont {Liu}}, \bibinfo {author} {\bibfnamefont {J.}~\bibnamefont {Yang}},\ and\ \bibinfo {author} {\bibfnamefont {C.}~\bibnamefont {Fang}},\ }\bibfield  {title} {\bibinfo {title} {Enumeration of spin-space groups: Toward a complete description of symmetries of magnetic orders},\ }\href {https://doi.org/10.1103/PhysRevX.14.031039} {\bibfield  {journal} {\bibinfo  {journal} {Phys. Rev. X}\ }\textbf {\bibinfo {volume} {14}},\ \bibinfo {pages} {031039} (\bibinfo {year} {2024})}\BibitemShut {NoStop}%
\bibitem [{\citenamefont {Yu}\ \emph {et~al.}(2025{\natexlab{a}})\citenamefont {Yu}, \citenamefont {Lyngby}, \citenamefont {Shishidou}, \citenamefont {Roig}, \citenamefont {Kreisel}, \citenamefont {Weinert}, \citenamefont {Andersen},\ and\ \citenamefont {Agterberg}}]{yuOddParityMagnetismDriven2025}%
  \BibitemOpen
  \bibfield  {author} {\bibinfo {author} {\bibfnamefont {Y.}~\bibnamefont {Yu}}, \bibinfo {author} {\bibfnamefont {M.~B.}\ \bibnamefont {Lyngby}}, \bibinfo {author} {\bibfnamefont {T.}~\bibnamefont {Shishidou}}, \bibinfo {author} {\bibfnamefont {M.}~\bibnamefont {Roig}}, \bibinfo {author} {\bibfnamefont {A.}~\bibnamefont {Kreisel}}, \bibinfo {author} {\bibfnamefont {M.}~\bibnamefont {Weinert}}, \bibinfo {author} {\bibfnamefont {B.~M.}\ \bibnamefont {Andersen}},\ and\ \bibinfo {author} {\bibfnamefont {D.~F.}\ \bibnamefont {Agterberg}},\ }\bibfield  {title} {\bibinfo {title} {Odd-parity magnetism driven by antiferromagnetic exchange},\ }\href {https://doi.org/10.1103/zk69-k6b2} {\bibfield  {journal} {\bibinfo  {journal} {Phys. Rev. Lett.}\ }\textbf {\bibinfo {volume} {135}},\ \bibinfo {pages} {046701} (\bibinfo {year} {2025}{\natexlab{a}})}\BibitemShut {NoStop}%
\bibitem [{\citenamefont {Hellenes}\ \emph {et~al.}(2024)\citenamefont {Hellenes}, \citenamefont {Jungwirth}, \citenamefont {Jaeschke-Ubiergo}, \citenamefont {Chakraborty}, \citenamefont {Sinova},\ and\ \citenamefont {Šmejkal}}]{hellenesPwaveMagnets2024}%
  \BibitemOpen
  \bibfield  {author} {\bibinfo {author} {\bibfnamefont {A.~B.}\ \bibnamefont {Hellenes}}, \bibinfo {author} {\bibfnamefont {T.}~\bibnamefont {Jungwirth}}, \bibinfo {author} {\bibfnamefont {R.}~\bibnamefont {Jaeschke-Ubiergo}}, \bibinfo {author} {\bibfnamefont {A.}~\bibnamefont {Chakraborty}}, \bibinfo {author} {\bibfnamefont {J.}~\bibnamefont {Sinova}},\ and\ \bibinfo {author} {\bibfnamefont {L.}~\bibnamefont {Šmejkal}},\ }\bibfield  {title} {\bibinfo {title} {$p$-wave magnets},\ }\bibfield  {journal} {\bibinfo  {journal} {arXiv:2309.01607}\ }\href {https://doi.org/10.48550/arXiv.2309.01607} {10.48550/arXiv.2309.01607} (\bibinfo {year} {2024})\BibitemShut {NoStop}%
\bibitem [{\citenamefont {Brekke}\ \emph {et~al.}(2024)\citenamefont {Brekke}, \citenamefont {Sukhachov}, \citenamefont {Giil}, \citenamefont {Brataas},\ and\ \citenamefont {Linder}}]{brekkeMinimalModelsTransport2024}%
  \BibitemOpen
  \bibfield  {author} {\bibinfo {author} {\bibfnamefont {B.}~\bibnamefont {Brekke}}, \bibinfo {author} {\bibfnamefont {P.}~\bibnamefont {Sukhachov}}, \bibinfo {author} {\bibfnamefont {H.~G.}\ \bibnamefont {Giil}}, \bibinfo {author} {\bibfnamefont {A.}~\bibnamefont {Brataas}},\ and\ \bibinfo {author} {\bibfnamefont {J.}~\bibnamefont {Linder}},\ }\bibfield  {title} {\bibinfo {title} {Minimal models and transport properties of unconventional $p$-wave magnets},\ }\href {https://doi.org/10.1103/PhysRevLett.133.236703} {\bibfield  {journal} {\bibinfo  {journal} {Phys. Rev. Lett.}\ }\textbf {\bibinfo {volume} {133}},\ \bibinfo {pages} {236703} (\bibinfo {year} {2024})}\BibitemShut {NoStop}%
\bibitem [{\citenamefont {Mitscherling}\ \emph {et~al.}(2026)\citenamefont {Mitscherling}, \citenamefont {Priessnitz}, \citenamefont {Geschner},\ and\ \citenamefont {Šmejkal}}]{mitscherlingMicroscopicOriginpwave2026}%
  \BibitemOpen
  \bibfield  {author} {\bibinfo {author} {\bibfnamefont {J.}~\bibnamefont {Mitscherling}}, \bibinfo {author} {\bibfnamefont {J.}~\bibnamefont {Priessnitz}}, \bibinfo {author} {\bibfnamefont {C.~K.}\ \bibnamefont {Geschner}},\ and\ \bibinfo {author} {\bibfnamefont {L.}~\bibnamefont {Šmejkal}},\ }\bibfield  {title} {\bibinfo {title} {Microscopic origin of $p$-wave magnetism},\ }\bibfield  {journal} {\bibinfo  {journal} {arXiv:2603.09736}\ }\href {https://doi.org/10.48550/arXiv.2603.09736} {10.48550/arXiv.2603.09736} (\bibinfo {year} {2026})\BibitemShut {NoStop}%
\bibitem [{\citenamefont {Edelstein}(1990)}]{edelsteinSpinPolarizationConduction1990}%
  \BibitemOpen
  \bibfield  {author} {\bibinfo {author} {\bibfnamefont {V.~M.}\ \bibnamefont {Edelstein}},\ }\bibfield  {title} {\bibinfo {title} {Spin polarization of conduction electrons induced by electric current in two-dimensional asymmetric electron systems},\ }\href {https://doi.org/10.1016/0038-1098(90)90963-C} {\bibfield  {journal} {\bibinfo  {journal} {Solid State Commun.}\ }\textbf {\bibinfo {volume} {73}},\ \bibinfo {pages} {233} (\bibinfo {year} {1990})}\BibitemShut {NoStop}%
\bibitem [{\citenamefont {Johansson}\ \emph {et~al.}(2016)\citenamefont {Johansson}, \citenamefont {Henk},\ and\ \citenamefont {Mertig}}]{johanssonTheoreticalAspectsEdelstein2016}%
  \BibitemOpen
  \bibfield  {author} {\bibinfo {author} {\bibfnamefont {A.}~\bibnamefont {Johansson}}, \bibinfo {author} {\bibfnamefont {J.}~\bibnamefont {Henk}},\ and\ \bibinfo {author} {\bibfnamefont {I.}~\bibnamefont {Mertig}},\ }\bibfield  {title} {\bibinfo {title} {Theoretical aspects of the {Edelstein} effect for anisotropic two-dimensional electron gas and topological insulators},\ }\href {https://doi.org/10.1103/PhysRevB.93.195440} {\bibfield  {journal} {\bibinfo  {journal} {Phys. Rev. B}\ }\textbf {\bibinfo {volume} {93}},\ \bibinfo {pages} {195440} (\bibinfo {year} {2016})}\BibitemShut {NoStop}%
\bibitem [{\citenamefont {Yang}\ \emph {et~al.}(2022)\citenamefont {Yang}, \citenamefont {Wang},\ and\ \citenamefont {Liu}}]{yangMomentumSpaceSpinAntivortex2022}%
  \BibitemOpen
  \bibfield  {author} {\bibinfo {author} {\bibfnamefont {K.}~\bibnamefont {Yang}}, \bibinfo {author} {\bibfnamefont {Y.}~\bibnamefont {Wang}},\ and\ \bibinfo {author} {\bibfnamefont {C.-X.}\ \bibnamefont {Liu}},\ }\bibfield  {title} {\bibinfo {title} {Momentum-space spin antivortex and spin transport in monolayer \ch{Pb}},\ }\href {https://doi.org/10.1103/PhysRevLett.128.166601} {\bibfield  {journal} {\bibinfo  {journal} {Phys. Rev. Lett.}\ }\textbf {\bibinfo {volume} {128}},\ \bibinfo {pages} {166601} (\bibinfo {year} {2022})}\BibitemShut {NoStop}%
\bibitem [{\citenamefont {Pan}\ \emph {et~al.}(2026{\natexlab{a}})\citenamefont {Pan}, \citenamefont {Jiang},\ and\ \citenamefont {Fabian}}]{panMultistateManipulationChargespin2026}%
  \BibitemOpen
  \bibfield  {author} {\bibinfo {author} {\bibfnamefont {W.}~\bibnamefont {Pan}}, \bibinfo {author} {\bibfnamefont {X.}~\bibnamefont {Jiang}},\ and\ \bibinfo {author} {\bibfnamefont {J.}~\bibnamefont {Fabian}},\ }\bibfield  {title} {\bibinfo {title} {Multistate manipulation of charge-spin conversion in two-dimensional ferroelectric bilayers},\ }\href {https://doi.org/10.1103/np2g-86h3} {\bibfield  {journal} {\bibinfo  {journal} {Phys. Rev. B}\ }\textbf {\bibinfo {volume} {114}},\ \bibinfo {pages} {115135} (\bibinfo {year} {2026}{\natexlab{a}})}\BibitemShut {NoStop}%
\bibitem [{\citenamefont {González-Hernández}\ \emph {et~al.}(2024)\citenamefont {González-Hernández}, \citenamefont {Ritzinger}, \citenamefont {Výborný}, \citenamefont {Železný},\ and\ \citenamefont {Manchon}}]{gonzalez-hernandezNonrelativisticTorqueEdelstein2024a}%
  \BibitemOpen
  \bibfield  {author} {\bibinfo {author} {\bibfnamefont {R.}~\bibnamefont {González-Hernández}}, \bibinfo {author} {\bibfnamefont {P.}~\bibnamefont {Ritzinger}}, \bibinfo {author} {\bibfnamefont {K.}~\bibnamefont {Výborný}}, \bibinfo {author} {\bibfnamefont {J.}~\bibnamefont {Železný}},\ and\ \bibinfo {author} {\bibfnamefont {A.}~\bibnamefont {Manchon}},\ }\bibfield  {title} {\bibinfo {title} {Non-relativistic torque and {Edelstein} effect in non-collinear magnets},\ }\href {https://doi.org/10.1038/s41467-024-51565-6} {\bibfield  {journal} {\bibinfo  {journal} {Nat. Commun.}\ }\textbf {\bibinfo {volume} {15}},\ \bibinfo {pages} {7663} (\bibinfo {year} {2024})}\BibitemShut {NoStop}%
\bibitem [{\citenamefont {Chakraborty}\ \emph {et~al.}(2025)\citenamefont {Chakraborty}, \citenamefont {Birk~Hellenes}, \citenamefont {{Jaeschke-Ubiergo}}, \citenamefont {Jungwirth}, \citenamefont {{\v S}mejkal},\ and\ \citenamefont {Sinova}}]{chakrabortyHighlyEfficientNonrelativistic2025}%
  \BibitemOpen
  \bibfield  {author} {\bibinfo {author} {\bibfnamefont {A.}~\bibnamefont {Chakraborty}}, \bibinfo {author} {\bibfnamefont {A.}~\bibnamefont {Birk~Hellenes}}, \bibinfo {author} {\bibfnamefont {R.}~\bibnamefont {{Jaeschke-Ubiergo}}}, \bibinfo {author} {\bibfnamefont {T.}~\bibnamefont {Jungwirth}}, \bibinfo {author} {\bibfnamefont {L.}~\bibnamefont {{\v S}mejkal}},\ and\ \bibinfo {author} {\bibfnamefont {J.}~\bibnamefont {Sinova}},\ }\bibfield  {title} {\bibinfo {title} {Highly efficient non-relativistic {Edelstein} effect in nodal $p$-wave magnets},\ }\href {https://doi.org/10.1038/s41467-025-62516-0} {\bibfield  {journal} {\bibinfo  {journal} {Nat. Commun.}\ }\textbf {\bibinfo {volume} {16}},\ \bibinfo {pages} {7270} (\bibinfo {year} {2025})}\BibitemShut {NoStop}%
\bibitem [{\citenamefont {Pari}\ \emph {et~al.}(2025)\citenamefont {Pari}, \citenamefont {{Jaeschke-Ubiergo}}, \citenamefont {Chakraborty}, \citenamefont {{\v S}mejkal},\ and\ \citenamefont {Sinova}}]{pariNonrelativisticLinearEdelstein2025}%
  \BibitemOpen
  \bibfield  {author} {\bibinfo {author} {\bibfnamefont {N.~A.~{\'A}.}\ \bibnamefont {Pari}}, \bibinfo {author} {\bibfnamefont {R.}~\bibnamefont {{Jaeschke-Ubiergo}}}, \bibinfo {author} {\bibfnamefont {A.}~\bibnamefont {Chakraborty}}, \bibinfo {author} {\bibfnamefont {L.}~\bibnamefont {{\v S}mejkal}},\ and\ \bibinfo {author} {\bibfnamefont {J.}~\bibnamefont {Sinova}},\ }\bibfield  {title} {\bibinfo {title} {Nonrelativistic linear {Edelstein} effect in helical \ch{EuIn2As2}},\ }\href {https://doi.org/10.1103/k9p4-tfhd} {\bibfield  {journal} {\bibinfo  {journal} {Physical Review B}\ }\textbf {\bibinfo {volume} {112}},\ \bibinfo {pages} {024404} (\bibinfo {year} {2025})}\BibitemShut {NoStop}%
\bibitem [{\citenamefont {Hu}\ \emph {et~al.}(2025)\citenamefont {Hu}, \citenamefont {Janson}, \citenamefont {Felser}, \citenamefont {McClarty}, \citenamefont {van~den Brink},\ and\ \citenamefont {Vergniory}}]{huSpinHallEdelstein2025}%
  \BibitemOpen
  \bibfield  {author} {\bibinfo {author} {\bibfnamefont {M.}~\bibnamefont {Hu}}, \bibinfo {author} {\bibfnamefont {O.}~\bibnamefont {Janson}}, \bibinfo {author} {\bibfnamefont {C.}~\bibnamefont {Felser}}, \bibinfo {author} {\bibfnamefont {P.}~\bibnamefont {McClarty}}, \bibinfo {author} {\bibfnamefont {J.}~\bibnamefont {van~den Brink}},\ and\ \bibinfo {author} {\bibfnamefont {M.~G.}\ \bibnamefont {Vergniory}},\ }\bibfield  {title} {\bibinfo {title} {Spin {Hall} and {Edelstein} effects in chiral non-collinear altermagnets},\ }\href {https://doi.org/10.1038/s41467-025-64271-8} {\bibfield  {journal} {\bibinfo  {journal} {Nat. Commun.}\ }\textbf {\bibinfo {volume} {16}},\ \bibinfo {pages} {8529} (\bibinfo {year} {2025})}\BibitemShut {NoStop}%
\bibitem [{\citenamefont {Song}\ \emph {et~al.}(2025)\citenamefont {Song}, \citenamefont {Stavrić}, \citenamefont {Barone}, \citenamefont {Droghetti}, \citenamefont {Antonenko}, \citenamefont {Venderbos}, \citenamefont {Occhialini}, \citenamefont {Ilyas}, \citenamefont {Ergeçen}, \citenamefont {Gedik}, \citenamefont {Cheong}, \citenamefont {Fernandes}, \citenamefont {Picozzi},\ and\ \citenamefont {Comin}}]{songElectricalSwitchingPwave2025}%
  \BibitemOpen
  \bibfield  {author} {\bibinfo {author} {\bibfnamefont {Q.}~\bibnamefont {Song}}, \bibinfo {author} {\bibfnamefont {S.}~\bibnamefont {Stavrić}}, \bibinfo {author} {\bibfnamefont {P.}~\bibnamefont {Barone}}, \bibinfo {author} {\bibfnamefont {A.}~\bibnamefont {Droghetti}}, \bibinfo {author} {\bibfnamefont {D.~S.}\ \bibnamefont {Antonenko}}, \bibinfo {author} {\bibfnamefont {J.~W.~F.}\ \bibnamefont {Venderbos}}, \bibinfo {author} {\bibfnamefont {C.~A.}\ \bibnamefont {Occhialini}}, \bibinfo {author} {\bibfnamefont {B.}~\bibnamefont {Ilyas}}, \bibinfo {author} {\bibfnamefont {E.}~\bibnamefont {Ergeçen}}, \bibinfo {author} {\bibfnamefont {N.}~\bibnamefont {Gedik}}, \bibinfo {author} {\bibfnamefont {S.-W.}\ \bibnamefont {Cheong}}, \bibinfo {author} {\bibfnamefont {R.~M.}\ \bibnamefont {Fernandes}}, \bibinfo {author} {\bibfnamefont {S.}~\bibnamefont {Picozzi}},\ and\ \bibinfo {author} {\bibfnamefont {R.}~\bibnamefont {Comin}},\ }\bibfield  {title} {\bibinfo {title} {Electrical switching of a $p$-wave magnet},\ }\href {https://doi.org/10.1038/s41586-025-09034-7} {\bibfield  {journal} {\bibinfo  {journal} {Nature}\ }\textbf {\bibinfo {volume} {642}},\ \bibinfo {pages} {64} (\bibinfo {year} {2025})}\BibitemShut {NoStop}%
\bibitem [{\citenamefont {Yamada}\ \emph {et~al.}(2025)\citenamefont {Yamada}, \citenamefont {Birch}, \citenamefont {Baral}, \citenamefont {Okumura}, \citenamefont {Nakano}, \citenamefont {Gao}, \citenamefont {Ezawa}, \citenamefont {Nomoto}, \citenamefont {Masell}, \citenamefont {Ishihara}, \citenamefont {Kolincio}, \citenamefont {Belopolski}, \citenamefont {Sagayama}, \citenamefont {Nakao}, \citenamefont {Ohishi}, \citenamefont {Ohhara}, \citenamefont {Kiyanagi}, \citenamefont {Nakajima}, \citenamefont {Tokura}, \citenamefont {Arima}, \citenamefont {Motome}, \citenamefont {Hirschmann},\ and\ \citenamefont {Hirschberger}}]{yamadaMetallicPwaveMagnet2025}%
  \BibitemOpen
  \bibfield  {author} {\bibinfo {author} {\bibfnamefont {R.}~\bibnamefont {Yamada}}, \bibinfo {author} {\bibfnamefont {M.~T.}\ \bibnamefont {Birch}}, \bibinfo {author} {\bibfnamefont {P.~R.}\ \bibnamefont {Baral}}, \bibinfo {author} {\bibfnamefont {S.}~\bibnamefont {Okumura}}, \bibinfo {author} {\bibfnamefont {R.}~\bibnamefont {Nakano}}, \bibinfo {author} {\bibfnamefont {S.}~\bibnamefont {Gao}}, \bibinfo {author} {\bibfnamefont {M.}~\bibnamefont {Ezawa}}, \bibinfo {author} {\bibfnamefont {T.}~\bibnamefont {Nomoto}}, \bibinfo {author} {\bibfnamefont {J.}~\bibnamefont {Masell}}, \bibinfo {author} {\bibfnamefont {Y.}~\bibnamefont {Ishihara}}, \bibinfo {author} {\bibfnamefont {K.~K.}\ \bibnamefont {Kolincio}}, \bibinfo {author} {\bibfnamefont {I.}~\bibnamefont {Belopolski}}, \bibinfo {author} {\bibfnamefont {H.}~\bibnamefont {Sagayama}}, \bibinfo {author} {\bibfnamefont {H.}~\bibnamefont {Nakao}}, \bibinfo {author} {\bibfnamefont {K.}~\bibnamefont {Ohishi}}, \bibinfo {author} {\bibfnamefont {T.}~\bibnamefont {Ohhara}}, \bibinfo {author} {\bibfnamefont {R.}~\bibnamefont {Kiyanagi}}, \bibinfo {author} {\bibfnamefont {T.}~\bibnamefont {Nakajima}}, \bibinfo {author} {\bibfnamefont {Y.}~\bibnamefont {Tokura}}, \bibinfo {author} {\bibfnamefont {T.-h.}\ \bibnamefont {Arima}}, \bibinfo {author} {\bibfnamefont {Y.}~\bibnamefont {Motome}}, \bibinfo {author} {\bibfnamefont {M.~M.}\ \bibnamefont {Hirschmann}},\ and\ \bibinfo {author} {\bibfnamefont {M.}~\bibnamefont {Hirschberger}},\ }\bibfield  {title} {\bibinfo {title} {A metallic $p$-wave magnet with commensurate spin helix},\ }\href {https://doi.org/10.1038/s41586-025-09633-4} {\bibfield  {journal} {\bibinfo  {journal} {Nature}\ }\textbf {\bibinfo {volume} {646}},\ \bibinfo {pages} {837} (\bibinfo {year} {2025})}\BibitemShut {NoStop}%
\bibitem [{\citenamefont {Cheng}\ \emph {et~al.}(2026)\citenamefont {Cheng}, \citenamefont {Yang}, \citenamefont {Gao}, \citenamefont {Priessnitz}, \citenamefont {Hao}, \citenamefont {Liu}, \citenamefont {Lou}, \citenamefont {Fedorov}, \citenamefont {Yao}, \citenamefont {Prots}, \citenamefont {Chen}, \citenamefont {Koban}, \citenamefont {Shi}, \citenamefont {Chan}, \citenamefont {Burkhardt}, \citenamefont {Goodge}, \citenamefont {Schnelle}, \citenamefont {Hasse}, \citenamefont {Ansari}, \citenamefont {Lu}, \citenamefont {Bencok}, \citenamefont {van~der Laan}, \citenamefont {Hashimoto}, \citenamefont {Lu}, \citenamefont {Osiecki}, \citenamefont {Liu}, \citenamefont {Cui}, \citenamefont {S{\'a}nchez-Barriga}, \citenamefont {Rader}, \citenamefont {Chen}, \citenamefont {Wang}, \citenamefont {Zang}, \citenamefont {Noohinejad}, \citenamefont {Wu}, \citenamefont {{\v{S}}mejkal}, \citenamefont {Liu}, \citenamefont {Liu},\ and\ \citenamefont {Felser}}]{chengEvidencePwaveMagnetism2026}%
  \BibitemOpen
  \bibfield  {author} {\bibinfo {author} {\bibfnamefont {E.}~\bibnamefont {Cheng}}, \bibinfo {author} {\bibfnamefont {Y.}~\bibnamefont {Yang}}, \bibinfo {author} {\bibfnamefont {Y.}~\bibnamefont {Gao}}, \bibinfo {author} {\bibfnamefont {J.}~\bibnamefont {Priessnitz}}, \bibinfo {author} {\bibfnamefont {Y.}~\bibnamefont {Hao}}, \bibinfo {author} {\bibfnamefont {J.}~\bibnamefont {Liu}}, \bibinfo {author} {\bibfnamefont {R.}~\bibnamefont {Lou}}, \bibinfo {author} {\bibfnamefont {A.}~\bibnamefont {Fedorov}}, \bibinfo {author} {\bibfnamefont {M.}~\bibnamefont {Yao}}, \bibinfo {author} {\bibfnamefont {Y.}~\bibnamefont {Prots}}, \bibinfo {author} {\bibfnamefont {H.}~\bibnamefont {Chen}}, \bibinfo {author} {\bibfnamefont {R.}~\bibnamefont {Koban}}, \bibinfo {author} {\bibfnamefont {X.}~\bibnamefont {Shi}}, \bibinfo {author} {\bibfnamefont {Y.-T.}\ \bibnamefont {Chan}}, \bibinfo {author} {\bibfnamefont {U.}~\bibnamefont {Burkhardt}}, \bibinfo {author} {\bibfnamefont {B.~H.}\ \bibnamefont {Goodge}}, \bibinfo {author} {\bibfnamefont {W.}~\bibnamefont {Schnelle}}, \bibinfo {author} {\bibfnamefont {V.}~\bibnamefont {Hasse}}, \bibinfo {author} {\bibfnamefont {J.}~\bibnamefont {Ansari}}, \bibinfo {author} {\bibfnamefont {Z.}~\bibnamefont {Lu}}, \bibinfo {author} {\bibfnamefont {P.}~\bibnamefont {Bencok}}, \bibinfo {author} {\bibfnamefont {G.}~\bibnamefont {van~der Laan}}, \bibinfo {author} {\bibfnamefont {M.}~\bibnamefont {Hashimoto}}, \bibinfo {author} {\bibfnamefont {D.}~\bibnamefont {Lu}}, \bibinfo {author} {\bibfnamefont {J.}~\bibnamefont {Osiecki}}, \bibinfo {author} {\bibfnamefont {Z.}~\bibnamefont {Liu}}, \bibinfo {author} {\bibfnamefont {S.}~\bibnamefont {Cui}}, \bibinfo {author} {\bibfnamefont {J.}~\bibnamefont {S{\'a}nchez-Barriga}}, \bibinfo {author} {\bibfnamefont {O.}~\bibnamefont {Rader}}, \bibinfo {author} {\bibfnamefont {Y.}~\bibnamefont {Chen}}, \bibinfo {author} {\bibfnamefont {H.}~\bibnamefont {Wang}}, \bibinfo {author} {\bibfnamefont {J.}~\bibnamefont {Zang}}, \bibinfo {author} {\bibfnamefont {L.}~\bibnamefont {Noohinejad}}, \bibinfo {author} {\bibfnamefont {W.}~\bibnamefont {Wu}}, \bibinfo {author} {\bibfnamefont {L.}~\bibnamefont {{\v{S}}mejkal}}, \bibinfo {author} {\bibfnamefont {J.}~\bibnamefont {Liu}}, \bibinfo {author} {\bibfnamefont {Z.}~\bibnamefont {Liu}},\ and\ \bibinfo {author} {\bibfnamefont {C.}~\bibnamefont {Felser}},\ }\bibfield  {title} {\bibinfo {title} {Evidence for $p$-wave magnetism in electronic band structure of metallic \ch{EuSi}},\ }\href {https://doi.org/10.1038/s41586-026-11295-9} {\bibfield  {journal} {\bibinfo  {journal} {Nature}\ }\textbf {\bibinfo {volume} {659}},\ \bibinfo {pages} {947} (\bibinfo {year} {2026})}\BibitemShut {NoStop}%
\bibitem [{\citenamefont {G{\"o}bel}\ \emph {et~al.}(2026)\citenamefont {G{\"o}bel}, \citenamefont {Saunderson}, \citenamefont {Opfermann}, \citenamefont {Schimpf}, \citenamefont {{\c S}a{\c s}{\i}o{\u g}lu},\ and\ \citenamefont {Lounis}}]{gobelExactTheoryChiralitydependent2026}%
  \BibitemOpen
  \bibfield  {author} {\bibinfo {author} {\bibfnamefont {B.}~\bibnamefont {G{\"o}bel}}, \bibinfo {author} {\bibfnamefont {T.~G.}\ \bibnamefont {Saunderson}}, \bibinfo {author} {\bibfnamefont {F.}~\bibnamefont {Opfermann}}, \bibinfo {author} {\bibfnamefont {L.}~\bibnamefont {Schimpf}}, \bibinfo {author} {\bibfnamefont {E.}~\bibnamefont {{\c S}a{\c s}{\i}o{\u g}lu}},\ and\ \bibinfo {author} {\bibfnamefont {S.}~\bibnamefont {Lounis}},\ }\bibfield  {title} {\bibinfo {title} {Exact theory of chirality-dependent $p$-wave magnetism and {Edelstein} effect in spin spirals},\ }\bibfield  {journal} {\bibinfo  {journal} {arXiv:2607.20094}\ }\href {https://doi.org/10.48550/arXiv.2607.20094} {10.48550/arXiv.2607.20094} (\bibinfo {year} {2026})\BibitemShut {NoStop}%
\bibitem [{\citenamefont {Li}\ \emph {et~al.}(2023)\citenamefont {Li}, \citenamefont {Xu}, \citenamefont {Liu}, \citenamefont {Li}, \citenamefont {Bellaiche},\ and\ \citenamefont {Xiang}}]{liRealisticSpinModel2023}%
  \BibitemOpen
  \bibfield  {author} {\bibinfo {author} {\bibfnamefont {X.}~\bibnamefont {Li}}, \bibinfo {author} {\bibfnamefont {C.}~\bibnamefont {Xu}}, \bibinfo {author} {\bibfnamefont {B.}~\bibnamefont {Liu}}, \bibinfo {author} {\bibfnamefont {X.}~\bibnamefont {Li}}, \bibinfo {author} {\bibfnamefont {L.}~\bibnamefont {Bellaiche}},\ and\ \bibinfo {author} {\bibfnamefont {H.}~\bibnamefont {Xiang}},\ }\bibfield  {title} {\bibinfo {title} {Realistic spin model for multiferroic \ch{NiI2}},\ }\href {https://doi.org/10.1103/PhysRevLett.131.036701} {\bibfield  {journal} {\bibinfo  {journal} {Phys. Rev. Lett.}\ }\textbf {\bibinfo {volume} {131}},\ \bibinfo {pages} {036701} (\bibinfo {year} {2023})}\BibitemShut {NoStop}%
\bibitem [{\citenamefont {Liu}\ \emph {et~al.}(2024{\natexlab{a}})\citenamefont {Liu}, \citenamefont {Wang}, \citenamefont {Yan}, \citenamefont {Xu}, \citenamefont {Hu}, \citenamefont {Zhang},\ and\ \citenamefont {Ji}}]{liuCompetingMultiferroicPhases2024}%
  \BibitemOpen
  \bibfield  {author} {\bibinfo {author} {\bibfnamefont {N.}~\bibnamefont {Liu}}, \bibinfo {author} {\bibfnamefont {C.}~\bibnamefont {Wang}}, \bibinfo {author} {\bibfnamefont {C.}~\bibnamefont {Yan}}, \bibinfo {author} {\bibfnamefont {C.}~\bibnamefont {Xu}}, \bibinfo {author} {\bibfnamefont {J.}~\bibnamefont {Hu}}, \bibinfo {author} {\bibfnamefont {Y.}~\bibnamefont {Zhang}},\ and\ \bibinfo {author} {\bibfnamefont {W.}~\bibnamefont {Ji}},\ }\bibfield  {title} {\bibinfo {title} {Competing multiferroic phases in monolayer and few-layer \ch{NiI2}},\ }\href {https://doi.org/10.1103/PhysRevB.109.195422} {\bibfield  {journal} {\bibinfo  {journal} {Phys. Rev. B}\ }\textbf {\bibinfo {volume} {109}},\ \bibinfo {pages} {195422} (\bibinfo {year} {2024}{\natexlab{a}})}\BibitemShut {NoStop}%
\bibitem [{\citenamefont {Pan}\ \emph {et~al.}(2026{\natexlab{b}})\citenamefont {Pan}, \citenamefont {Chen}, \citenamefont {Jiang}, \citenamefont {Wang}, \citenamefont {Wu}, \citenamefont {Zhu}, \citenamefont {Xu}, \citenamefont {Li}, \citenamefont {Feng}, \citenamefont {Zhang}, \citenamefont {Gu}, \citenamefont {Duan},\ and\ \citenamefont {Xu}}]{panLongrangeMagnetoelectricityTypeII2026}%
  \BibitemOpen
  \bibfield  {author} {\bibinfo {author} {\bibfnamefont {W.}~\bibnamefont {Pan}}, \bibinfo {author} {\bibfnamefont {Z.}~\bibnamefont {Chen}}, \bibinfo {author} {\bibfnamefont {T.}~\bibnamefont {Jiang}}, \bibinfo {author} {\bibfnamefont {H.}~\bibnamefont {Wang}}, \bibinfo {author} {\bibfnamefont {D.}~\bibnamefont {Wu}}, \bibinfo {author} {\bibfnamefont {W.}~\bibnamefont {Zhu}}, \bibinfo {author} {\bibfnamefont {Z.}~\bibnamefont {Xu}}, \bibinfo {author} {\bibfnamefont {L.}~\bibnamefont {Li}}, \bibinfo {author} {\bibfnamefont {J.}~\bibnamefont {Feng}}, \bibinfo {author} {\bibfnamefont {T.}~\bibnamefont {Zhang}}, \bibinfo {author} {\bibfnamefont {B.-L.}\ \bibnamefont {Gu}}, \bibinfo {author} {\bibfnamefont {W.}~\bibnamefont {Duan}},\ and\ \bibinfo {author} {\bibfnamefont {C.}~\bibnamefont {Xu}},\ }\bibfield  {title} {\bibinfo {title} {Long-range magnetoelectricity in type-{II} multiferroic \ch{NiI2}},\ }\href {https://doi.org/10.1073/pnas.2530708123} {\bibfield  {journal} {\bibinfo  {journal} {Proc. Natl. Acad. Sci. U.S.A.}\ }\textbf {\bibinfo {volume} {123}},\ \bibinfo {pages} {e2530708123} (\bibinfo {year} {2026}{\natexlab{b}})}\BibitemShut {NoStop}%
\bibitem [{\citenamefont {Song}\ \emph {et~al.}(2022)\citenamefont {Song}, \citenamefont {Occhialini}, \citenamefont {Ergeçen}, \citenamefont {Ilyas}, \citenamefont {Amoroso}, \citenamefont {Barone}, \citenamefont {Kapeghian}, \citenamefont {Watanabe}, \citenamefont {Taniguchi}, \citenamefont {Botana}, \citenamefont {Picozzi}, \citenamefont {Gedik},\ and\ \citenamefont {Comin}}]{songEvidenceSinglelayerVan2022}%
  \BibitemOpen
  \bibfield  {author} {\bibinfo {author} {\bibfnamefont {Q.}~\bibnamefont {Song}}, \bibinfo {author} {\bibfnamefont {C.~A.}\ \bibnamefont {Occhialini}}, \bibinfo {author} {\bibfnamefont {E.}~\bibnamefont {Ergeçen}}, \bibinfo {author} {\bibfnamefont {B.}~\bibnamefont {Ilyas}}, \bibinfo {author} {\bibfnamefont {D.}~\bibnamefont {Amoroso}}, \bibinfo {author} {\bibfnamefont {P.}~\bibnamefont {Barone}}, \bibinfo {author} {\bibfnamefont {J.}~\bibnamefont {Kapeghian}}, \bibinfo {author} {\bibfnamefont {K.}~\bibnamefont {Watanabe}}, \bibinfo {author} {\bibfnamefont {T.}~\bibnamefont {Taniguchi}}, \bibinfo {author} {\bibfnamefont {A.~S.}\ \bibnamefont {Botana}}, \bibinfo {author} {\bibfnamefont {S.}~\bibnamefont {Picozzi}}, \bibinfo {author} {\bibfnamefont {N.}~\bibnamefont {Gedik}},\ and\ \bibinfo {author} {\bibfnamefont {R.}~\bibnamefont {Comin}},\ }\bibfield  {title} {\bibinfo {title} {Evidence for a single-layer van der {Waals} multiferroic},\ }\href {https://doi.org/10.1038/s41586-021-04337-x} {\bibfield  {journal} {\bibinfo  {journal} {Nature}\ }\textbf {\bibinfo {volume} {602}},\ \bibinfo {pages} {601} (\bibinfo {year} {2022})}\BibitemShut {NoStop}%
\bibitem [{\citenamefont {Amini}\ \emph {et~al.}(2024)\citenamefont {Amini}, \citenamefont {Fumega}, \citenamefont {González-Herrero}, \citenamefont {Vaňo}, \citenamefont {Kezilebieke}, \citenamefont {Lado},\ and\ \citenamefont {Liljeroth}}]{aminiAtomicScaleVisualizationMultiferroicity2024}%
  \BibitemOpen
  \bibfield  {author} {\bibinfo {author} {\bibfnamefont {M.}~\bibnamefont {Amini}}, \bibinfo {author} {\bibfnamefont {A.~O.}\ \bibnamefont {Fumega}}, \bibinfo {author} {\bibfnamefont {H.}~\bibnamefont {González-Herrero}}, \bibinfo {author} {\bibfnamefont {V.}~\bibnamefont {Vaňo}}, \bibinfo {author} {\bibfnamefont {S.}~\bibnamefont {Kezilebieke}}, \bibinfo {author} {\bibfnamefont {J.~L.}\ \bibnamefont {Lado}},\ and\ \bibinfo {author} {\bibfnamefont {P.}~\bibnamefont {Liljeroth}},\ }\bibfield  {title} {\bibinfo {title} {Atomic-scale visualization of multiferroicity in monolayer \ch{NiI2}},\ }\href {https://doi.org/10.1002/adma.202311342} {\bibfield  {journal} {\bibinfo  {journal} {Adv. Mater.}\ }\textbf {\bibinfo {volume} {36}},\ \bibinfo {pages} {2311342} (\bibinfo {year} {2024})}\BibitemShut {NoStop}%
\bibitem [{\citenamefont {Miao}\ \emph {et~al.}(2025)\citenamefont {Miao}, \citenamefont {Liu}, \citenamefont {Zhang}, \citenamefont {Zhou}, \citenamefont {Wang}, \citenamefont {Wang}, \citenamefont {Ji},\ and\ \citenamefont {Fu}}]{miaoSpinresolvedImagingAtomicscale2025}%
  \BibitemOpen
  \bibfield  {author} {\bibinfo {author} {\bibfnamefont {M.-P.}\ \bibnamefont {Miao}}, \bibinfo {author} {\bibfnamefont {N.}~\bibnamefont {Liu}}, \bibinfo {author} {\bibfnamefont {W.-H.}\ \bibnamefont {Zhang}}, \bibinfo {author} {\bibfnamefont {J.-W.}\ \bibnamefont {Zhou}}, \bibinfo {author} {\bibfnamefont {D.-B.}\ \bibnamefont {Wang}}, \bibinfo {author} {\bibfnamefont {C.}~\bibnamefont {Wang}}, \bibinfo {author} {\bibfnamefont {W.}~\bibnamefont {Ji}},\ and\ \bibinfo {author} {\bibfnamefont {Y.-S.}\ \bibnamefont {Fu}},\ }\bibfield  {title} {\bibinfo {title} {Spin-resolved imaging of atomic-scale helimagnetism in mono- and bilayer \ch{NiI2}},\ }\href {https://doi.org/10.1073/pnas.2422868122} {\bibfield  {journal} {\bibinfo  {journal} {Proc. Natl. Acad. Sci. U.S.A.}\ }\textbf {\bibinfo {volume} {122}},\ \bibinfo {pages} {e2422868122} (\bibinfo {year} {2025})}\BibitemShut {NoStop}%
\bibitem [{\citenamefont {Lebedev}\ \emph {et~al.}(2023)\citenamefont {Lebedev}, \citenamefont {Gish}, \citenamefont {Garvey}, \citenamefont {Stanev}, \citenamefont {Choi}, \citenamefont {Georgopoulos}, \citenamefont {Song}, \citenamefont {Park}, \citenamefont {Watanabe}, \citenamefont {Taniguchi}, \citenamefont {Stern}, \citenamefont {Sangwan},\ and\ \citenamefont {Hersam}}]{lebedevElectricalInterrogationThicknessDependent2023}%
  \BibitemOpen
  \bibfield  {author} {\bibinfo {author} {\bibfnamefont {D.}~\bibnamefont {Lebedev}}, \bibinfo {author} {\bibfnamefont {J.~T.}\ \bibnamefont {Gish}}, \bibinfo {author} {\bibfnamefont {E.~S.}\ \bibnamefont {Garvey}}, \bibinfo {author} {\bibfnamefont {T.~K.}\ \bibnamefont {Stanev}}, \bibinfo {author} {\bibfnamefont {J.}~\bibnamefont {Choi}}, \bibinfo {author} {\bibfnamefont {L.}~\bibnamefont {Georgopoulos}}, \bibinfo {author} {\bibfnamefont {T.~W.}\ \bibnamefont {Song}}, \bibinfo {author} {\bibfnamefont {H.~Y.}\ \bibnamefont {Park}}, \bibinfo {author} {\bibfnamefont {K.}~\bibnamefont {Watanabe}}, \bibinfo {author} {\bibfnamefont {T.}~\bibnamefont {Taniguchi}}, \bibinfo {author} {\bibfnamefont {N.~P.}\ \bibnamefont {Stern}}, \bibinfo {author} {\bibfnamefont {V.~K.}\ \bibnamefont {Sangwan}},\ and\ \bibinfo {author} {\bibfnamefont {M.~C.}\ \bibnamefont {Hersam}},\ }\bibfield  {title} {\bibinfo {title} {Electrical interrogation of thickness-dependent multiferroic phase transitions in the {2D} antiferromagnetic semiconductor \ch{NiI2}},\ }\href {https://doi.org/10.1002/adfm.202212568} {\bibfield  {journal} {\bibinfo  {journal} {Adv. Funct. Mater.}\ }\textbf {\bibinfo {volume} {33}},\ \bibinfo {pages} {2212568} (\bibinfo {year} {2023})}\BibitemShut {NoStop}%
\bibitem [{\citenamefont {Liu}\ \emph {et~al.}(2023)\citenamefont {Liu}, \citenamefont {Zhang}, \citenamefont {Liu}, \citenamefont {Wan}, \citenamefont {Du}, \citenamefont {Gu},\ and\ \citenamefont {Kou}}]{liuDensityFunctionalTheory2023}%
  \BibitemOpen
  \bibfield  {author} {\bibinfo {author} {\bibfnamefont {M.}~\bibnamefont {Liu}}, \bibinfo {author} {\bibfnamefont {L.}~\bibnamefont {Zhang}}, \bibinfo {author} {\bibfnamefont {J.}~\bibnamefont {Liu}}, \bibinfo {author} {\bibfnamefont {T.~L.}\ \bibnamefont {Wan}}, \bibinfo {author} {\bibfnamefont {A.}~\bibnamefont {Du}}, \bibinfo {author} {\bibfnamefont {Y.}~\bibnamefont {Gu}},\ and\ \bibinfo {author} {\bibfnamefont {L.}~\bibnamefont {Kou}},\ }\bibfield  {title} {\bibinfo {title} {Density functional theory studies on magnetic manipulation in \ch{NiI2} layers},\ }\href {https://doi.org/10.1021/acsaelm.2c01479} {\bibfield  {journal} {\bibinfo  {journal} {ACS Appl. Electron. Mater.}\ }\textbf {\bibinfo {volume} {5}},\ \bibinfo {pages} {920} (\bibinfo {year} {2023})}\BibitemShut {NoStop}%
\bibitem [{\citenamefont {Zhang}\ \emph {et~al.}(2024)\citenamefont {Zhang}, \citenamefont {Pi},\ and\ \citenamefont {Zhou}}]{zhangBulkPhotovoltaicEffects2024}%
  \BibitemOpen
  \bibfield  {author} {\bibinfo {author} {\bibfnamefont {C.}~\bibnamefont {Zhang}}, \bibinfo {author} {\bibfnamefont {H.}~\bibnamefont {Pi}},\ and\ \bibinfo {author} {\bibfnamefont {J.}~\bibnamefont {Zhou}},\ }\bibfield  {title} {\bibinfo {title} {Bulk photovoltaic effects in helimagnets},\ }\href {https://doi.org/10.1103/PhysRevB.110.L041104} {\bibfield  {journal} {\bibinfo  {journal} {Phys. Rev. B}\ }\textbf {\bibinfo {volume} {110}},\ \bibinfo {pages} {L041104} (\bibinfo {year} {2024})}\BibitemShut {NoStop}%
\bibitem [{\citenamefont {Hodt}\ \emph {et~al.}(2025)\citenamefont {Hodt}, \citenamefont {Bentmann},\ and\ \citenamefont {Linder}}]{hodtFateWaveSpin2025}%
  \BibitemOpen
  \bibfield  {author} {\bibinfo {author} {\bibfnamefont {E.~W.}\ \bibnamefont {Hodt}}, \bibinfo {author} {\bibfnamefont {H.}~\bibnamefont {Bentmann}},\ and\ \bibinfo {author} {\bibfnamefont {J.}~\bibnamefont {Linder}},\ }\bibfield  {title} {\bibinfo {title} {Fate of $p$-wave spin polarization in helimagnets with {Rashba} spin-orbit coupling},\ }\href {https://doi.org/10.1103/PhysRevB.111.205416} {\bibfield  {journal} {\bibinfo  {journal} {Phys. Rev. B}\ }\textbf {\bibinfo {volume} {111}},\ \bibinfo {pages} {205416} (\bibinfo {year} {2025})}\BibitemShut {NoStop}%
\bibitem [{\citenamefont {Etxebarria}\ \emph {et~al.}(2025)\citenamefont {Etxebarria}, \citenamefont {{Perez-Mato}}, \citenamefont {Tasci},\ and\ \citenamefont {Elcoro}}]{etxebarriaCrystalTensorProperties2025}%
  \BibitemOpen
  \bibfield  {author} {\bibinfo {author} {\bibfnamefont {J.}~\bibnamefont {Etxebarria}}, \bibinfo {author} {\bibfnamefont {J.~M.}\ \bibnamefont {{Perez-Mato}}}, \bibinfo {author} {\bibfnamefont {E.~S.}\ \bibnamefont {Tasci}},\ and\ \bibinfo {author} {\bibfnamefont {L.}~\bibnamefont {Elcoro}},\ }\bibfield  {title} {\bibinfo {title} {Crystal tensor properties of magnetic materials with and without spin--orbit coupling. {Application} of spin point groups as approximate symmetries},\ }\href {https://doi.org/10.1107/S2053273325004127} {\bibfield  {journal} {\bibinfo  {journal} {Acta Crystallogr. Sect. A}\ }\textbf {\bibinfo {volume} {81}},\ \bibinfo {pages} {317} (\bibinfo {year} {2025})}\BibitemShut {NoStop}%
\bibitem [{\citenamefont {Katsura}\ \emph {et~al.}(2005)\citenamefont {Katsura}, \citenamefont {Nagaosa},\ and\ \citenamefont {Balatsky}}]{katsuraSpinCurrentMagnetoelectric2005}%
  \BibitemOpen
  \bibfield  {author} {\bibinfo {author} {\bibfnamefont {H.}~\bibnamefont {Katsura}}, \bibinfo {author} {\bibfnamefont {N.}~\bibnamefont {Nagaosa}},\ and\ \bibinfo {author} {\bibfnamefont {A.~V.}\ \bibnamefont {Balatsky}},\ }\bibfield  {title} {\bibinfo {title} {Spin current and magnetoelectric effect in noncollinear magnets},\ }\href {https://doi.org/10.1103/PhysRevLett.95.057205} {\bibfield  {journal} {\bibinfo  {journal} {Phys. Rev. Lett.}\ }\textbf {\bibinfo {volume} {95}},\ \bibinfo {pages} {057205} (\bibinfo {year} {2005})}\BibitemShut {NoStop}%
\bibitem [{\citenamefont {Xiang}\ \emph {et~al.}(2011)\citenamefont {Xiang}, \citenamefont {Kan}, \citenamefont {Zhang}, \citenamefont {Whangbo},\ and\ \citenamefont {Gong}}]{xiangGeneralTheoryFerroelectric2011}%
  \BibitemOpen
  \bibfield  {author} {\bibinfo {author} {\bibfnamefont {H.~J.}\ \bibnamefont {Xiang}}, \bibinfo {author} {\bibfnamefont {E.~J.}\ \bibnamefont {Kan}}, \bibinfo {author} {\bibfnamefont {Y.}~\bibnamefont {Zhang}}, \bibinfo {author} {\bibfnamefont {M.-H.}\ \bibnamefont {Whangbo}},\ and\ \bibinfo {author} {\bibfnamefont {X.~G.}\ \bibnamefont {Gong}},\ }\bibfield  {title} {\bibinfo {title} {General theory for the ferroelectric polarization induced by spin-spiral order},\ }\href {https://doi.org/10.1103/PhysRevLett.107.157202} {\bibfield  {journal} {\bibinfo  {journal} {Phys. Rev. Lett.}\ }\textbf {\bibinfo {volume} {107}},\ \bibinfo {pages} {157202} (\bibinfo {year} {2011})}\BibitemShut {NoStop}%
\bibitem [{\citenamefont {Wang}\ \emph {et~al.}(2026)\citenamefont {Wang}, \citenamefont {Jiang}, \citenamefont {Pan}, \citenamefont {Wang}, \citenamefont {Wang}, \citenamefont {Tian}, \citenamefont {Li}, \citenamefont {Zhao}, \citenamefont {Zhang}, \citenamefont {Wang}, \citenamefont {Yang}, \citenamefont {Xiang}, \citenamefont {Xu}, \citenamefont {Feng},\ and\ \citenamefont {Zhang}}]{wangMicroscopicEvidenceSpinDriven2026}%
  \BibitemOpen
  \bibfield  {author} {\bibinfo {author} {\bibfnamefont {H.}~\bibnamefont {Wang}}, \bibinfo {author} {\bibfnamefont {T.}~\bibnamefont {Jiang}}, \bibinfo {author} {\bibfnamefont {W.}~\bibnamefont {Pan}}, \bibinfo {author} {\bibfnamefont {X.}~\bibnamefont {Wang}}, \bibinfo {author} {\bibfnamefont {H.}~\bibnamefont {Wang}}, \bibinfo {author} {\bibfnamefont {J.}~\bibnamefont {Tian}}, \bibinfo {author} {\bibfnamefont {L.}~\bibnamefont {Li}}, \bibinfo {author} {\bibfnamefont {D.}~\bibnamefont {Zhao}}, \bibinfo {author} {\bibfnamefont {Q.}~\bibnamefont {Zhang}}, \bibinfo {author} {\bibfnamefont {C.}~\bibnamefont {Wang}}, \bibinfo {author} {\bibfnamefont {Y.}~\bibnamefont {Yang}}, \bibinfo {author} {\bibfnamefont {H.}~\bibnamefont {Xiang}}, \bibinfo {author} {\bibfnamefont {C.}~\bibnamefont {Xu}}, \bibinfo {author} {\bibfnamefont {D.}~\bibnamefont {Feng}},\ and\ \bibinfo {author} {\bibfnamefont {T.}~\bibnamefont {Zhang}},\ }\bibfield  {title} {\bibinfo {title} {Microscopic evidence of spin-driven multiferroicity and topological spin textures in monolayer \ch{NiI2}},\ }\href {https://doi.org/10.1103/4hzc-bm2f} {\bibfield  {journal} {\bibinfo  {journal} {Phys. Rev. Lett.}\ }\textbf {\bibinfo {volume} {136}},\ \bibinfo {pages} {026402} (\bibinfo {year} {2026})}\BibitemShut {NoStop}%
\bibitem [{\citenamefont {Priessnitz}\ \emph {et~al.}(2026)\citenamefont {Priessnitz}, \citenamefont {Hellenes}, \citenamefont {Comin},\ and\ \citenamefont {{\v{S}}mejkal}}]{priessnitzFerroelectricpwaveMagnets2026}%
  \BibitemOpen
  \bibfield  {author} {\bibinfo {author} {\bibfnamefont {J.}~\bibnamefont {Priessnitz}}, \bibinfo {author} {\bibfnamefont {A.~B.}\ \bibnamefont {Hellenes}}, \bibinfo {author} {\bibfnamefont {R.}~\bibnamefont {Comin}},\ and\ \bibinfo {author} {\bibfnamefont {L.}~\bibnamefont {{\v{S}}mejkal}},\ }\bibfield  {title} {\bibinfo {title} {Ferroelectric $p$-wave magnets},\ }\bibfield  {journal} {\bibinfo  {journal} {arXiv:2603.19107}\ }\href {https://doi.org/10.48550/arXiv.2603.19107} {10.48550/arXiv.2603.19107} (\bibinfo {year} {2026})\BibitemShut {NoStop}%
\bibitem [{\citenamefont {Kuindersma}\ \emph {et~al.}(1981)\citenamefont {Kuindersma}, \citenamefont {Sanchez},\ and\ \citenamefont {Haas}}]{kuindersmaMagneticStructuralInvestigations1981}%
  \BibitemOpen
  \bibfield  {author} {\bibinfo {author} {\bibfnamefont {S.~R.}\ \bibnamefont {Kuindersma}}, \bibinfo {author} {\bibfnamefont {J.~P.}\ \bibnamefont {Sanchez}},\ and\ \bibinfo {author} {\bibfnamefont {C.}~\bibnamefont {Haas}},\ }\bibfield  {title} {\bibinfo {title} {Magnetic and structural investigations on \ch{NiI2} and \ch{CoI2}},\ }\href {https://doi.org/10.1016/0378-4363(81)90100-5} {\bibfield  {journal} {\bibinfo  {journal} {Physica B+C}\ }\textbf {\bibinfo {volume} {111}},\ \bibinfo {pages} {231} (\bibinfo {year} {1981})}\BibitemShut {NoStop}%
\bibitem [{\citenamefont {Kurumaji}\ \emph {et~al.}(2013)\citenamefont {Kurumaji}, \citenamefont {Seki}, \citenamefont {Ishiwata}, \citenamefont {Murakawa}, \citenamefont {Kaneko},\ and\ \citenamefont {Tokura}}]{kurumajiMagnetoelectricResponsesInduced2013}%
  \BibitemOpen
  \bibfield  {author} {\bibinfo {author} {\bibfnamefont {T.}~\bibnamefont {Kurumaji}}, \bibinfo {author} {\bibfnamefont {S.}~\bibnamefont {Seki}}, \bibinfo {author} {\bibfnamefont {S.}~\bibnamefont {Ishiwata}}, \bibinfo {author} {\bibfnamefont {H.}~\bibnamefont {Murakawa}}, \bibinfo {author} {\bibfnamefont {Y.}~\bibnamefont {Kaneko}},\ and\ \bibinfo {author} {\bibfnamefont {Y.}~\bibnamefont {Tokura}},\ }\bibfield  {title} {\bibinfo {title} {Magnetoelectric responses induced by domain rearrangement and spin structural change in triangular-lattice helimagnets \ch{NiI2} and \ch{CoI2}},\ }\href {https://doi.org/10.1103/PhysRevB.87.014429} {\bibfield  {journal} {\bibinfo  {journal} {Phys. Rev. B}\ }\textbf {\bibinfo {volume} {87}},\ \bibinfo {pages} {014429} (\bibinfo {year} {2013})}\BibitemShut {NoStop}%
\bibitem [{\citenamefont {Ju}\ \emph {et~al.}(2021)\citenamefont {Ju}, \citenamefont {Lee}, \citenamefont {Kim}, \citenamefont {Choi}, \citenamefont {Roh}, \citenamefont {Son}, \citenamefont {Park}, \citenamefont {Kim}, \citenamefont {Jung}, \citenamefont {Kim}, \citenamefont {Kim}, \citenamefont {Park},\ and\ \citenamefont {Lee}}]{juPossiblePersistenceMultiferroic2021}%
  \BibitemOpen
  \bibfield  {author} {\bibinfo {author} {\bibfnamefont {H.}~\bibnamefont {Ju}}, \bibinfo {author} {\bibfnamefont {Y.}~\bibnamefont {Lee}}, \bibinfo {author} {\bibfnamefont {K.-T.}\ \bibnamefont {Kim}}, \bibinfo {author} {\bibfnamefont {I.~H.}\ \bibnamefont {Choi}}, \bibinfo {author} {\bibfnamefont {C.~J.}\ \bibnamefont {Roh}}, \bibinfo {author} {\bibfnamefont {S.}~\bibnamefont {Son}}, \bibinfo {author} {\bibfnamefont {P.}~\bibnamefont {Park}}, \bibinfo {author} {\bibfnamefont {J.~H.}\ \bibnamefont {Kim}}, \bibinfo {author} {\bibfnamefont {T.~S.}\ \bibnamefont {Jung}}, \bibinfo {author} {\bibfnamefont {J.~H.}\ \bibnamefont {Kim}}, \bibinfo {author} {\bibfnamefont {K.~H.}\ \bibnamefont {Kim}}, \bibinfo {author} {\bibfnamefont {J.-G.}\ \bibnamefont {Park}},\ and\ \bibinfo {author} {\bibfnamefont {J.~S.}\ \bibnamefont {Lee}},\ }\bibfield  {title} {\bibinfo {title} {Possible persistence of multiferroic order down to bilayer limit of van der {Waals} material \ch{NiI2}},\ }\href {https://doi.org/10.1021/acs.nanolett.1c01095} {\bibfield  {journal} {\bibinfo  {journal} {Nano Lett.}\ }\textbf {\bibinfo {volume} {21}},\ \bibinfo {pages} {5126} (\bibinfo {year} {2021})}\BibitemShut {NoStop}%
\bibitem [{sup()}]{supp}%
  \BibitemOpen
  \href@noop {} {}\bibinfo {note} {See Supplemental Material for more details on symmetry constraints on the Edelstein tensor and the $\mathcal{T}$-odd linear-response formula, additional results for the minimal tight-binding model, helical-period dependence, $\mathbf{k}$-resolved Edelstein response and Fermi surfaces with SOC, spin-plane-orientation and initial-phase dependences, in-plane electric-field-direction dependence, the Edelstein effect in weak-SOC monolayer \ch{NiCl2}, and integration-mesh convergence tests, which includes Refs.~\cite{yuIdentifyingOrientedSpin2026,zeleznySpinorbitTorquesLocally2017,gonzalez-hernandezNonrelativisticTorqueEdelstein2024a,etxebarriaCrystalTensorProperties2025,chakrabortyHighlyEfficientNonrelativistic2025,songEvidenceSinglelayerVan2022,liRealisticSpinModel2023,aminiAtomicScaleVisualizationMultiferroicity2024,panLongrangeMagnetoelectricityTypeII2026,campbellIntroducingUnifiedMagnetic2022,pizziWannier90CommunityCode2020,xiangGeneralTheoryFerroelectric2011,wangMicroscopicEvidenceSpinDriven2026,ghojavandStraintunableMagneticMagnonic2024}}\BibitemShut {NoStop}%
\bibitem [{\citenamefont {Campbell}\ \emph {et~al.}(2022)\citenamefont {Campbell}, \citenamefont {Stokes}, \citenamefont {{Perez-Mato}},\ and\ \citenamefont {{Rodr{\'i}guez-Carvajal}}}]{campbellIntroducingUnifiedMagnetic2022}%
  \BibitemOpen
  \bibfield  {author} {\bibinfo {author} {\bibfnamefont {B.~J.}\ \bibnamefont {Campbell}}, \bibinfo {author} {\bibfnamefont {H.~T.}\ \bibnamefont {Stokes}}, \bibinfo {author} {\bibfnamefont {J.~M.}\ \bibnamefont {{Perez-Mato}}},\ and\ \bibinfo {author} {\bibfnamefont {J.}~\bibnamefont {{Rodr{\'i}guez-Carvajal}}},\ }\bibfield  {title} {\bibinfo {title} {Introducing a unified magnetic space-group symbol},\ }\href {https://doi.org/10.1107/S2053273321012912} {\bibfield  {journal} {\bibinfo  {journal} {Acta Crystallogr. Sect. A}\ }\textbf {\bibinfo {volume} {78}},\ \bibinfo {pages} {99} (\bibinfo {year} {2022})}\BibitemShut {NoStop}%
\bibitem [{\citenamefont {Li}\ \emph {et~al.}(2024)\citenamefont {Li}, \citenamefont {Zhang}, \citenamefont {Chen}, \citenamefont {Xu},\ and\ \citenamefont {Xiang}}]{liEffectsKitaevInteraction2024}%
  \BibitemOpen
  \bibfield  {author} {\bibinfo {author} {\bibfnamefont {L.}~\bibnamefont {Li}}, \bibinfo {author} {\bibfnamefont {B.}~\bibnamefont {Zhang}}, \bibinfo {author} {\bibfnamefont {Z.}~\bibnamefont {Chen}}, \bibinfo {author} {\bibfnamefont {C.}~\bibnamefont {Xu}},\ and\ \bibinfo {author} {\bibfnamefont {H.}~\bibnamefont {Xiang}},\ }\bibfield  {title} {\bibinfo {title} {Effects of {Kitaev} interaction on magnetic order and anisotropy},\ }\href {https://doi.org/10.1103/PhysRevB.110.214435} {\bibfield  {journal} {\bibinfo  {journal} {Phys. Rev. B}\ }\textbf {\bibinfo {volume} {110}},\ \bibinfo {pages} {214435} (\bibinfo {year} {2024})}\BibitemShut {NoStop}%
\bibitem [{\citenamefont {Yu}\ \emph {et~al.}(2026)\citenamefont {Yu}, \citenamefont {Chen}, \citenamefont {Zhu}, \citenamefont {Li}, \citenamefont {Xiong}, \citenamefont {Li}, \citenamefont {Liu},\ and\ \citenamefont {Liu}}]{yuIdentifyingOrientedSpin2026}%
  \BibitemOpen
  \bibfield  {author} {\bibinfo {author} {\bibfnamefont {Y.}~\bibnamefont {Yu}}, \bibinfo {author} {\bibfnamefont {X.}~\bibnamefont {Chen}}, \bibinfo {author} {\bibfnamefont {Y.}~\bibnamefont {Zhu}}, \bibinfo {author} {\bibfnamefont {Y.}~\bibnamefont {Li}}, \bibinfo {author} {\bibfnamefont {R.}~\bibnamefont {Xiong}}, \bibinfo {author} {\bibfnamefont {J.}~\bibnamefont {Li}}, \bibinfo {author} {\bibfnamefont {Y.}~\bibnamefont {Liu}},\ and\ \bibinfo {author} {\bibfnamefont {Q.}~\bibnamefont {Liu}},\ }\bibfield  {title} {\bibinfo {title} {Identifying oriented spin space groups and related physical properties using an online platform {FINDSPINGROUP}},\ }\href {https://doi.org/10.1093/nsr/nwag614} {\bibfield  {journal} {\bibinfo  {journal} {Natl. Sci. Rev.}\ ,\ \bibinfo {pages} {nwag614}} (\bibinfo {year} {2026})}\BibitemShut {NoStop}%
\bibitem [{\citenamefont {{\v Z}elezn{\'y}}(2026)}]{zeleznySymmetrPythonPackage2026}%
  \BibitemOpen
  \bibfield  {author} {\bibinfo {author} {\bibfnamefont {J.}~\bibnamefont {{\v Z}elezn{\'y}}},\ }\bibfield  {title} {\bibinfo {title} {Symmetr: A python package for determining symmetry properties of crystals},\ }\href {https://doi.org/10.1016/j.cpc.2026.110309} {\bibfield  {journal} {\bibinfo  {journal} {Comput. Phys. Commun.}\ }\textbf {\bibinfo {volume} {328}},\ \bibinfo {pages} {110309} (\bibinfo {year} {2026})}\BibitemShut {NoStop}%
\bibitem [{\citenamefont {Železný}\ \emph {et~al.}(2017)\citenamefont {Železný}, \citenamefont {Gao}, \citenamefont {Manchon}, \citenamefont {Freimuth}, \citenamefont {Mokrousov}, \citenamefont {Zemen}, \citenamefont {Mašek}, \citenamefont {Sinova},\ and\ \citenamefont {Jungwirth}}]{zeleznySpinorbitTorquesLocally2017}%
  \BibitemOpen
  \bibfield  {author} {\bibinfo {author} {\bibfnamefont {J.}~\bibnamefont {Železný}}, \bibinfo {author} {\bibfnamefont {H.}~\bibnamefont {Gao}}, \bibinfo {author} {\bibfnamefont {A.}~\bibnamefont {Manchon}}, \bibinfo {author} {\bibfnamefont {F.}~\bibnamefont {Freimuth}}, \bibinfo {author} {\bibfnamefont {Y.}~\bibnamefont {Mokrousov}}, \bibinfo {author} {\bibfnamefont {J.}~\bibnamefont {Zemen}}, \bibinfo {author} {\bibfnamefont {J.}~\bibnamefont {Mašek}}, \bibinfo {author} {\bibfnamefont {J.}~\bibnamefont {Sinova}},\ and\ \bibinfo {author} {\bibfnamefont {T.}~\bibnamefont {Jungwirth}},\ }\bibfield  {title} {\bibinfo {title} {Spin-orbit torques in locally and globally noncentrosymmetric crystals: Antiferromagnets and ferromagnets},\ }\href {https://doi.org/10.1103/PhysRevB.95.014403} {\bibfield  {journal} {\bibinfo  {journal} {Phys. Rev. B}\ }\textbf {\bibinfo {volume} {95}},\ \bibinfo {pages} {014403} (\bibinfo {year} {2017})}\BibitemShut {NoStop}%
\bibitem [{\citenamefont {Pan}\ and\ \citenamefont {Fabian}(2026)}]{panTunableEdelsteinEffect2026}%
  \BibitemOpen
  \bibfield  {author} {\bibinfo {author} {\bibfnamefont {W.}~\bibnamefont {Pan}}\ and\ \bibinfo {author} {\bibfnamefont {J.}~\bibnamefont {Fabian}},\ }\bibfield  {title} {\bibinfo {title} {Tunable {Edelstein} effect in the intrinsic two-dimensional ferroelectric metal \ch{PtBi2}},\ }\href {https://doi.org/10.1103/j5s5-m7j5} {\bibfield  {journal} {\bibinfo  {journal} {Phys. Rev. B}\ }\textbf {\bibinfo {volume} {113}},\ \bibinfo {pages} {165140} (\bibinfo {year} {2026})}\BibitemShut {NoStop}%
\bibitem [{\citenamefont {Ghojavand}\ \emph {et~al.}(2024)\citenamefont {Ghojavand}, \citenamefont {Soenen}, \citenamefont {Rezaei}, \citenamefont {Alaei}, \citenamefont {Sevik},\ and\ \citenamefont {Milo{\v s}evi{\'c}}}]{ghojavandStraintunableMagneticMagnonic2024}%
  \BibitemOpen
  \bibfield  {author} {\bibinfo {author} {\bibfnamefont {A.}~\bibnamefont {Ghojavand}}, \bibinfo {author} {\bibfnamefont {M.}~\bibnamefont {Soenen}}, \bibinfo {author} {\bibfnamefont {N.}~\bibnamefont {Rezaei}}, \bibinfo {author} {\bibfnamefont {M.}~\bibnamefont {Alaei}}, \bibinfo {author} {\bibfnamefont {C.}~\bibnamefont {Sevik}},\ and\ \bibinfo {author} {\bibfnamefont {M.~V.}\ \bibnamefont {Milo{\v s}evi{\'c}}},\ }\bibfield  {title} {\bibinfo {title} {Strain-tunable magnetic and magnonic states in {Ni}-dihalide monolayers},\ }\href {https://doi.org/10.1103/PhysRevMaterials.8.114401} {\bibfield  {journal} {\bibinfo  {journal} {Phys. Rev. Mater.}\ }\textbf {\bibinfo {volume} {8}},\ \bibinfo {pages} {114401} (\bibinfo {year} {2024})}\BibitemShut {NoStop}%
\bibitem [{\citenamefont {Kapeghian}\ \emph {et~al.}(2024)\citenamefont {Kapeghian}, \citenamefont {Amoroso}, \citenamefont {Occhialini}, \citenamefont {Martins}, \citenamefont {Song}, \citenamefont {Smith}, \citenamefont {Sanchez}, \citenamefont {Kong}, \citenamefont {Comin}, \citenamefont {Barone}, \citenamefont {Dup{\'e}}, \citenamefont {Verstraete},\ and\ \citenamefont {Botana}}]{kapeghianEffectsPressureElectronic2024}%
  \BibitemOpen
  \bibfield  {author} {\bibinfo {author} {\bibfnamefont {J.}~\bibnamefont {Kapeghian}}, \bibinfo {author} {\bibfnamefont {D.}~\bibnamefont {Amoroso}}, \bibinfo {author} {\bibfnamefont {C.~A.}\ \bibnamefont {Occhialini}}, \bibinfo {author} {\bibfnamefont {L.~G.~P.}\ \bibnamefont {Martins}}, \bibinfo {author} {\bibfnamefont {Q.}~\bibnamefont {Song}}, \bibinfo {author} {\bibfnamefont {J.~S.}\ \bibnamefont {Smith}}, \bibinfo {author} {\bibfnamefont {J.~J.}\ \bibnamefont {Sanchez}}, \bibinfo {author} {\bibfnamefont {J.}~\bibnamefont {Kong}}, \bibinfo {author} {\bibfnamefont {R.}~\bibnamefont {Comin}}, \bibinfo {author} {\bibfnamefont {P.}~\bibnamefont {Barone}}, \bibinfo {author} {\bibfnamefont {B.}~\bibnamefont {Dup{\'e}}}, \bibinfo {author} {\bibfnamefont {M.~J.}\ \bibnamefont {Verstraete}},\ and\ \bibinfo {author} {\bibfnamefont {A.~S.}\ \bibnamefont {Botana}},\ }\bibfield  {title} {\bibinfo {title} {Effects of pressure on the electronic and magnetic properties of bulk \ch{NiI2}},\ }\href {https://doi.org/10.1103/PhysRevB.109.014403} {\bibfield  {journal} {\bibinfo  {journal} {Phys. Rev. B}\ }\textbf {\bibinfo {volume} {109}},\ \bibinfo {pages} {014403} (\bibinfo {year} {2024})}\BibitemShut {NoStop}%
\bibitem [{\citenamefont {Liu}\ \emph {et~al.}(2025)\citenamefont {Liu}, \citenamefont {Su}, \citenamefont {Gu}, \citenamefont {Zhang}, \citenamefont {Xia}, \citenamefont {Wang}, \citenamefont {Xiao}, \citenamefont {Zhang}, \citenamefont {Cui}, \citenamefont {Huang}, \citenamefont {Wei}, \citenamefont {Zou}, \citenamefont {Xi}, \citenamefont {Mei},\ and\ \citenamefont {Dai}}]{liuSurprisingPressureinducedMagnetic2025}%
  \BibitemOpen
  \bibfield  {author} {\bibinfo {author} {\bibfnamefont {Q.}~\bibnamefont {Liu}}, \bibinfo {author} {\bibfnamefont {W.}~\bibnamefont {Su}}, \bibinfo {author} {\bibfnamefont {Y.}~\bibnamefont {Gu}}, \bibinfo {author} {\bibfnamefont {X.}~\bibnamefont {Zhang}}, \bibinfo {author} {\bibfnamefont {X.}~\bibnamefont {Xia}}, \bibinfo {author} {\bibfnamefont {L.}~\bibnamefont {Wang}}, \bibinfo {author} {\bibfnamefont {K.}~\bibnamefont {Xiao}}, \bibinfo {author} {\bibfnamefont {N.}~\bibnamefont {Zhang}}, \bibinfo {author} {\bibfnamefont {X.}~\bibnamefont {Cui}}, \bibinfo {author} {\bibfnamefont {M.}~\bibnamefont {Huang}}, \bibinfo {author} {\bibfnamefont {C.}~\bibnamefont {Wei}}, \bibinfo {author} {\bibfnamefont {X.}~\bibnamefont {Zou}}, \bibinfo {author} {\bibfnamefont {B.}~\bibnamefont {Xi}}, \bibinfo {author} {\bibfnamefont {J.-W.}\ \bibnamefont {Mei}},\ and\ \bibinfo {author} {\bibfnamefont {J.-F.}\ \bibnamefont {Dai}},\ }\bibfield  {title} {\bibinfo {title} {Surprising pressure-induced magnetic transformations from helimagnetic order to antiferromagnetic state in \ch{NiI2}},\ }\href {https://doi.org/10.1038/s41467-025-59561-0} {\bibfield  {journal} {\bibinfo  {journal} {Nat. Commun.}\ }\textbf {\bibinfo {volume} {16}},\ \bibinfo {pages} {4221} (\bibinfo {year} {2025})}\BibitemShut {NoStop}%
\bibitem [{\citenamefont {Stern}\ \emph {et~al.}(2006)\citenamefont {Stern}, \citenamefont {Ghosh}, \citenamefont {Xiang}, \citenamefont {Zhu}, \citenamefont {Samarth},\ and\ \citenamefont {Awschalom}}]{sternCurrentInducedPolarizationSpin2006}%
  \BibitemOpen
  \bibfield  {author} {\bibinfo {author} {\bibfnamefont {N.~P.}\ \bibnamefont {Stern}}, \bibinfo {author} {\bibfnamefont {S.}~\bibnamefont {Ghosh}}, \bibinfo {author} {\bibfnamefont {G.}~\bibnamefont {Xiang}}, \bibinfo {author} {\bibfnamefont {M.}~\bibnamefont {Zhu}}, \bibinfo {author} {\bibfnamefont {N.}~\bibnamefont {Samarth}},\ and\ \bibinfo {author} {\bibfnamefont {D.~D.}\ \bibnamefont {Awschalom}},\ }\bibfield  {title} {\bibinfo {title} {Current-induced polarization and the spin hall effect at room temperature},\ }\href {https://doi.org/10.1103/PhysRevLett.97.126603} {\bibfield  {journal} {\bibinfo  {journal} {Phys. Rev. Lett.}\ }\textbf {\bibinfo {volume} {97}},\ \bibinfo {pages} {126603} (\bibinfo {year} {2006})}\BibitemShut {NoStop}%
\bibitem [{\citenamefont {Liu}\ \emph {et~al.}(2024{\natexlab{b}})\citenamefont {Liu}, \citenamefont {Ren},\ and\ \citenamefont {Picozzi}}]{liuSpinChiralityDrivenMultiferroicityVan2024}%
  \BibitemOpen
  \bibfield  {author} {\bibinfo {author} {\bibfnamefont {C.}~\bibnamefont {Liu}}, \bibinfo {author} {\bibfnamefont {W.}~\bibnamefont {Ren}},\ and\ \bibinfo {author} {\bibfnamefont {S.}~\bibnamefont {Picozzi}},\ }\bibfield  {title} {\bibinfo {title} {Spin-chirality-driven multiferroicity in van der {Waals} monolayers},\ }\href {https://doi.org/10.1103/PhysRevLett.132.086802} {\bibfield  {journal} {\bibinfo  {journal} {Phys. Rev. Lett.}\ }\textbf {\bibinfo {volume} {132}},\ \bibinfo {pages} {086802} (\bibinfo {year} {2024}{\natexlab{b}})}\BibitemShut {NoStop}%
\bibitem [{\citenamefont {Amoroso}\ \emph {et~al.}(2020)\citenamefont {Amoroso}, \citenamefont {Barone},\ and\ \citenamefont {Picozzi}}]{amorosoSpontaneousSkyrmionicLattice2020a}%
  \BibitemOpen
  \bibfield  {author} {\bibinfo {author} {\bibfnamefont {D.}~\bibnamefont {Amoroso}}, \bibinfo {author} {\bibfnamefont {P.}~\bibnamefont {Barone}},\ and\ \bibinfo {author} {\bibfnamefont {S.}~\bibnamefont {Picozzi}},\ }\bibfield  {title} {\bibinfo {title} {Spontaneous skyrmionic lattice from anisotropic symmetric exchange in a {Ni}-halide monolayer},\ }\href {https://doi.org/10.1038/s41467-020-19535-w} {\bibfield  {journal} {\bibinfo  {journal} {Nat. Commun.}\ }\textbf {\bibinfo {volume} {11}},\ \bibinfo {pages} {5784} (\bibinfo {year} {2020})}\BibitemShut {NoStop}%
\bibitem [{\citenamefont {Yu}\ \emph {et~al.}(2025{\natexlab{b}})\citenamefont {Yu}, \citenamefont {Ni}, \citenamefont {Yao},\ and\ \citenamefont {Cao}}]{yuMicroscopicOriginMagnetoferroelectricity2025}%
  \BibitemOpen
  \bibfield  {author} {\bibinfo {author} {\bibfnamefont {H.-S.}\ \bibnamefont {Yu}}, \bibinfo {author} {\bibfnamefont {X.-S.}\ \bibnamefont {Ni}}, \bibinfo {author} {\bibfnamefont {D.-X.}\ \bibnamefont {Yao}},\ and\ \bibinfo {author} {\bibfnamefont {K.}~\bibnamefont {Cao}},\ }\bibfield  {title} {\bibinfo {title} {Microscopic origin of magnetoferroelectricity in monolayer \ch{NiBr2} and \ch{NiI2}},\ }\href {https://doi.org/10.1103/PhysRevB.111.094440} {\bibfield  {journal} {\bibinfo  {journal} {Phys. Rev. B}\ }\textbf {\bibinfo {volume} {111}},\ \bibinfo {pages} {094440} (\bibinfo {year} {2025}{\natexlab{b}})}\BibitemShut {NoStop}%
\bibitem [{\citenamefont {Chen}\ \emph {et~al.}(2022)\citenamefont {Chen}, \citenamefont {Khosravian}, \citenamefont {Lado},\ and\ \citenamefont {Ramires}}]{chenDesigningSpintexturedFlat2022}%
  \BibitemOpen
  \bibfield  {author} {\bibinfo {author} {\bibfnamefont {G.}~\bibnamefont {Chen}}, \bibinfo {author} {\bibfnamefont {M.}~\bibnamefont {Khosravian}}, \bibinfo {author} {\bibfnamefont {J.~L.}\ \bibnamefont {Lado}},\ and\ \bibinfo {author} {\bibfnamefont {A.}~\bibnamefont {Ramires}},\ }\bibfield  {title} {\bibinfo {title} {Designing spin-textured flat bands in twisted graphene multilayers via helimagnet encapsulation},\ }\href {https://doi.org/10.1088/2053-1583/ac4af8} {\bibfield  {journal} {\bibinfo  {journal} {2D Mater.}\ }\textbf {\bibinfo {volume} {9}},\ \bibinfo {pages} {024002} (\bibinfo {year} {2022})}\BibitemShut {NoStop}%
\bibitem [{\citenamefont {Chyczewski}\ \emph {et~al.}(2026)\citenamefont {Chyczewski}, \citenamefont {Xu},\ and\ \citenamefont {Zhu}}]{chyczewskiInterfacialMagnetotransportNiI22026}%
  \BibitemOpen
  \bibfield  {author} {\bibinfo {author} {\bibfnamefont {S.~T.}\ \bibnamefont {Chyczewski}}, \bibinfo {author} {\bibfnamefont {X.}~\bibnamefont {Xu}},\ and\ \bibinfo {author} {\bibfnamefont {W.}~\bibnamefont {Zhu}},\ }\bibfield  {title} {\bibinfo {title} {Interfacial magnetotransport in a \ch{NiI2}/graphene heterostructure},\ }\bibfield  {journal} {\bibinfo  {journal} {arXiv:2606.16594}\ }\href {https://doi.org/10.48550/arXiv.2606.16594} {10.48550/arXiv.2606.16594} (\bibinfo {year} {2026})\BibitemShut {NoStop}%
\bibitem [{\citenamefont {Kresse}\ and\ \citenamefont {Furthmüller}(1996)}]{kresseEfficientIterativeSchemes1996}%
  \BibitemOpen
  \bibfield  {author} {\bibinfo {author} {\bibfnamefont {G.}~\bibnamefont {Kresse}}\ and\ \bibinfo {author} {\bibfnamefont {J.}~\bibnamefont {Furthmüller}},\ }\bibfield  {title} {\bibinfo {title} {Efficient iterative schemes for ab initio total-energy calculations using a plane-wave basis set},\ }\href {https://doi.org/10.1103/PhysRevB.54.11169} {\bibfield  {journal} {\bibinfo  {journal} {Phys. Rev. B}\ }\textbf {\bibinfo {volume} {54}},\ \bibinfo {pages} {11169} (\bibinfo {year} {1996})}\BibitemShut {NoStop}%
\bibitem [{\citenamefont {Blöchl}(1994)}]{blochlProjectorAugmentedwaveMethod1994}%
  \BibitemOpen
  \bibfield  {author} {\bibinfo {author} {\bibfnamefont {P.~E.}\ \bibnamefont {Blöchl}},\ }\bibfield  {title} {\bibinfo {title} {Projector augmented-wave method},\ }\href {https://doi.org/10.1103/PhysRevB.50.17953} {\bibfield  {journal} {\bibinfo  {journal} {Phys. Rev. B}\ }\textbf {\bibinfo {volume} {50}},\ \bibinfo {pages} {17953} (\bibinfo {year} {1994})}\BibitemShut {NoStop}%
\bibitem [{\citenamefont {Perdew}\ \emph {et~al.}(1996)\citenamefont {Perdew}, \citenamefont {Burke},\ and\ \citenamefont {Ernzerhof}}]{perdewGeneralizedGradientApproximation1996}%
  \BibitemOpen
  \bibfield  {author} {\bibinfo {author} {\bibfnamefont {J.~P.}\ \bibnamefont {Perdew}}, \bibinfo {author} {\bibfnamefont {K.}~\bibnamefont {Burke}},\ and\ \bibinfo {author} {\bibfnamefont {M.}~\bibnamefont {Ernzerhof}},\ }\bibfield  {title} {\bibinfo {title} {Generalized gradient approximation made simple},\ }\href {https://doi.org/10.1103/PhysRevLett.77.3865} {\bibfield  {journal} {\bibinfo  {journal} {Phys. Rev. Lett.}\ }\textbf {\bibinfo {volume} {77}},\ \bibinfo {pages} {3865} (\bibinfo {year} {1996})}\BibitemShut {NoStop}%
\bibitem [{\citenamefont {Liechtenstein}\ \emph {et~al.}(1995)\citenamefont {Liechtenstein}, \citenamefont {Anisimov},\ and\ \citenamefont {Zaanen}}]{liechtensteinDensityfunctionalTheoryStrong1995}%
  \BibitemOpen
  \bibfield  {author} {\bibinfo {author} {\bibfnamefont {A.~I.}\ \bibnamefont {Liechtenstein}}, \bibinfo {author} {\bibfnamefont {V.~I.}\ \bibnamefont {Anisimov}},\ and\ \bibinfo {author} {\bibfnamefont {J.}~\bibnamefont {Zaanen}},\ }\bibfield  {title} {\bibinfo {title} {Density-functional theory and strong interactions: Orbital ordering in {Mott-Hubbard} insulators},\ }\href {https://doi.org/10.1103/PhysRevB.52.R5467} {\bibfield  {journal} {\bibinfo  {journal} {Phys. Rev. B}\ }\textbf {\bibinfo {volume} {52}},\ \bibinfo {pages} {R5467} (\bibinfo {year} {1995})}\BibitemShut {NoStop}%
\bibitem [{\citenamefont {Wang}\ \emph {et~al.}(2021)\citenamefont {Wang}, \citenamefont {Xu}, \citenamefont {Liu}, \citenamefont {Tang},\ and\ \citenamefont {Geng}}]{wangVASPKITUserfriendlyInterface2021}%
  \BibitemOpen
  \bibfield  {author} {\bibinfo {author} {\bibfnamefont {V.}~\bibnamefont {Wang}}, \bibinfo {author} {\bibfnamefont {N.}~\bibnamefont {Xu}}, \bibinfo {author} {\bibfnamefont {J.-C.}\ \bibnamefont {Liu}}, \bibinfo {author} {\bibfnamefont {G.}~\bibnamefont {Tang}},\ and\ \bibinfo {author} {\bibfnamefont {W.-T.}\ \bibnamefont {Geng}},\ }\bibfield  {title} {\bibinfo {title} {{VASPKIT}: A user-friendly interface facilitating high-throughput computing and analysis using vasp code},\ }\href {https://doi.org/10.1016/j.cpc.2021.108033} {\bibfield  {journal} {\bibinfo  {journal} {Comput. Phys. Commun.}\ }\textbf {\bibinfo {volume} {267}},\ \bibinfo {pages} {108033} (\bibinfo {year} {2021})}\BibitemShut {NoStop}%
\bibitem [{\citenamefont {{King-Smith}}\ and\ \citenamefont {Vanderbilt}(1993)}]{king-smithTheoryPolarizationCrystalline1993}%
  \BibitemOpen
  \bibfield  {author} {\bibinfo {author} {\bibfnamefont {R.~D.}\ \bibnamefont {{King-Smith}}}\ and\ \bibinfo {author} {\bibfnamefont {D.}~\bibnamefont {Vanderbilt}},\ }\bibfield  {title} {\bibinfo {title} {Theory of polarization of crystalline solids},\ }\href {https://doi.org/10.1103/PhysRevB.47.1651} {\bibfield  {journal} {\bibinfo  {journal} {Phys. Rev. B}\ }\textbf {\bibinfo {volume} {47}},\ \bibinfo {pages} {1651} (\bibinfo {year} {1993})}\BibitemShut {NoStop}%
\bibitem [{\citenamefont {Pizzi}\ \emph {et~al.}(2020)\citenamefont {Pizzi}, \citenamefont {Vitale}, \citenamefont {Arita}, \citenamefont {Blügel}, \citenamefont {Freimuth}, \citenamefont {Géranton}, \citenamefont {Gibertini}, \citenamefont {Gresch}, \citenamefont {Johnson}, \citenamefont {Koretsune}, \citenamefont {Ibañez-Azpiroz}, \citenamefont {Lee}, \citenamefont {Lihm}, \citenamefont {Marchand}, \citenamefont {Marrazzo}, \citenamefont {Mokrousov}, \citenamefont {Mustafa}, \citenamefont {Nohara}, \citenamefont {Nomura}, \citenamefont {Paulatto}, \citenamefont {Poncé}, \citenamefont {Ponweiser}, \citenamefont {Qiao}, \citenamefont {Thöle}, \citenamefont {Tsirkin}, \citenamefont {Wierzbowska}, \citenamefont {Marzari}, \citenamefont {Vanderbilt}, \citenamefont {Souza}, \citenamefont {Mostofi},\ and\ \citenamefont {Yates}}]{pizziWannier90CommunityCode2020}%
  \BibitemOpen
  \bibfield  {author} {\bibinfo {author} {\bibfnamefont {G.}~\bibnamefont {Pizzi}}, \bibinfo {author} {\bibfnamefont {V.}~\bibnamefont {Vitale}}, \bibinfo {author} {\bibfnamefont {R.}~\bibnamefont {Arita}}, \bibinfo {author} {\bibfnamefont {S.}~\bibnamefont {Blügel}}, \bibinfo {author} {\bibfnamefont {F.}~\bibnamefont {Freimuth}}, \bibinfo {author} {\bibfnamefont {G.}~\bibnamefont {Géranton}}, \bibinfo {author} {\bibfnamefont {M.}~\bibnamefont {Gibertini}}, \bibinfo {author} {\bibfnamefont {D.}~\bibnamefont {Gresch}}, \bibinfo {author} {\bibfnamefont {C.}~\bibnamefont {Johnson}}, \bibinfo {author} {\bibfnamefont {T.}~\bibnamefont {Koretsune}}, \bibinfo {author} {\bibfnamefont {J.}~\bibnamefont {Ibañez-Azpiroz}}, \bibinfo {author} {\bibfnamefont {H.}~\bibnamefont {Lee}}, \bibinfo {author} {\bibfnamefont {J.-M.}\ \bibnamefont {Lihm}}, \bibinfo {author} {\bibfnamefont {D.}~\bibnamefont {Marchand}}, \bibinfo {author} {\bibfnamefont {A.}~\bibnamefont {Marrazzo}}, \bibinfo {author} {\bibfnamefont {Y.}~\bibnamefont {Mokrousov}}, \bibinfo {author} {\bibfnamefont {J.~I.}\ \bibnamefont {Mustafa}}, \bibinfo {author} {\bibfnamefont {Y.}~\bibnamefont {Nohara}}, \bibinfo {author} {\bibfnamefont {Y.}~\bibnamefont {Nomura}}, \bibinfo {author} {\bibfnamefont {L.}~\bibnamefont {Paulatto}}, \bibinfo {author} {\bibfnamefont {S.}~\bibnamefont {Poncé}}, \bibinfo {author} {\bibfnamefont {T.}~\bibnamefont {Ponweiser}}, \bibinfo {author} {\bibfnamefont {J.}~\bibnamefont {Qiao}}, \bibinfo {author} {\bibfnamefont {F.}~\bibnamefont {Thöle}}, \bibinfo {author} {\bibfnamefont {S.~S.}\ \bibnamefont {Tsirkin}}, \bibinfo {author} {\bibfnamefont {M.}~\bibnamefont {Wierzbowska}}, \bibinfo {author} {\bibfnamefont {N.}~\bibnamefont {Marzari}}, \bibinfo {author} {\bibfnamefont {D.}~\bibnamefont {Vanderbilt}}, \bibinfo {author} {\bibfnamefont {I.}~\bibnamefont {Souza}}, \bibinfo {author} {\bibfnamefont {A.~A.}\ \bibnamefont {Mostofi}},\ and\ \bibinfo {author} {\bibfnamefont {J.~R.}\ \bibnamefont {Yates}},\ }\bibfield  {title} {\bibinfo {title} {Wannier90 as a community code: new features and applications},\ }\href {https://doi.org/10.1088/1361-648X/ab51ff} {\bibfield  {journal} {\bibinfo  {journal} {J. Phys.: Condens. Matter}\ }\textbf {\bibinfo {volume} {32}},\ \bibinfo {pages} {165902} (\bibinfo {year} {2020})}\BibitemShut {NoStop}%
\bibitem [{\citenamefont {{\v{Z}}elezn{\'y}}()}]{ZeleznyjWannierlinearresponseBitbucket}%
  \BibitemOpen
  \bibfield  {author} {\bibinfo {author} {\bibfnamefont {J.}~\bibnamefont {{\v{Z}}elezn{\'y}}},\ }\href@noop {} {\bibinfo {title} {Wannier linear response (\textsc{linres})}},\ \bibinfo {howpublished} {\url{https://bitbucket.org/zeleznyj/wannier-linear-response/src/master/}}\BibitemShut {NoStop}%
\bibitem [{\citenamefont {Freimuth}\ \emph {et~al.}(2014)\citenamefont {Freimuth}, \citenamefont {Blügel},\ and\ \citenamefont {Mokrousov}}]{freimuthSpinorbitTorquesCo2014}%
  \BibitemOpen
  \bibfield  {author} {\bibinfo {author} {\bibfnamefont {F.}~\bibnamefont {Freimuth}}, \bibinfo {author} {\bibfnamefont {S.}~\bibnamefont {Blügel}},\ and\ \bibinfo {author} {\bibfnamefont {Y.}~\bibnamefont {Mokrousov}},\ }\bibfield  {title} {\bibinfo {title} {Spin-orbit torques in \ch{Co/Pt}(111) and \ch{Mn/W}(001) magnetic bilayers from first principles},\ }\href {https://doi.org/10.1103/PhysRevB.90.174423} {\bibfield  {journal} {\bibinfo  {journal} {Phys. Rev. B}\ }\textbf {\bibinfo {volume} {90}},\ \bibinfo {pages} {174423} (\bibinfo {year} {2014})}\BibitemShut {NoStop}%
\end{thebibliography}
\end{document}